\documentclass[aps,prl,reprint,amsmath,amssymb]{revtex4-2}
\usepackage{graphicx}
\usepackage{tikz}
\usetikzlibrary{arrows.meta,calc,patterns,decorations.markings,positioning}
\usepackage[hidelinks]{hyperref}
\usepackage{xeCJK}
\newcommand{\tr}{\operatorname{tr}}

\newcommand{\papertitle}{The (Kaluza-Klein, super) form-factor / periodic Wilson-loop duality}
\newcommand{\paperauthor}{Yichao Tang (唐一朝)}

\begin{document}

\title{\papertitle}

\author{\paperauthor}
\email{yichao_tang@brown.edu}
\affiliation{Department of Physics, Brown University, Providence, RI 02912, USA}

\begin{abstract}
We propose a gauge-invariant definition of the periodic Wilson loop dual to chiral super form factors of Kaluza-Klein half-BPS operators in planar $\mathcal N=4$ super Yang--Mills theory.
Form factors are dual to the linear response of once-winding Wilson loops on the compactified spacetime $\mathbb R^{1,2}\times S^1$ to a certain flat-connection holonomy and complex scalar background.
We prove the duality at weak coupling at the integrand level in Lorentz harmonic chiral superspace.
At strong coupling, we show that bosonic and fermionic T-dualities map this vacuum deformation to the axion--dilaton mode sourced by the chiral top component of the half-BPS multiplet.
\end{abstract}

\maketitle

\section{Introduction}

The scattering amplitude in planar $\mathcal N=4$ super Yang--Mills (SYM) theory with gauge group $SU(N)$ is dual to a null polygonal Wilson loop~\cite{Alday:2007hr,Brandhuber:2007yx,Mason:2010yk,Caron-Huot:2010ryg}.
This property underlies many important developments, including dual conformal symmetry~\cite{Drummond:2007au,Drummond:2008vq}, the dual superconformal anomaly~\cite{Caron-Huot:2011zgw,Bullimore:2011kg,Caron-Huot:2011dec}, and the pentagon OPE~\cite{Alday:2010ku,Basso:2013vsa,Basso:2014koa,Basso:2015rta}.
At strong coupling, the duality follows from T-duality, which allows amplitude computations through minimal surfaces in AdS~\cite{Alday:2007hr,BM:fermionic,Beisert:2008iq}.

It has been a long-standing dream to extend this duality to more general observables, starting with half-BPS form factors~\cite{Brandhuber:2010ad}.
Through trial and error, a physical picture has gradually emerged, and it has been conjectured that the form factor is dual to a periodic Wilson loop.
There is ample evidence that such a dual exists.
At weak coupling, summing over Feynman diagrams ``within one period'' in Feynman gauge reproduces MHV form factors up to two loops~\cite{Brandhuber:2010ad,Li:2024twoloop}.
At strong coupling, T-duality relates disk worldsheets with a closed-string insertion for a light operator to minimal surfaces bounded by infinite periodic zigzag Wilson lines~\cite{Alday:FF,Maldacena:FF,Gao:FF}.
Moreover, based on this physical picture, techniques such as (directional) dual conformal symmetry~\cite{Bianchi:2018rrj,Lin:2021lqo}, the periodic $\bar q$ equation~\cite{He:2026periodic}, and the pentagon OPE~\cite{Sever:2020jjx,Sever:2021born,Sever:2021xga,Basso:2023bwv} have been adapted from scattering amplitudes to form factors, yielding many results~\cite{Li:2024twoloop,Dixon:2022rse,Basso:2024hlx,Dixon:2022xqh,Guo:2021fourpoint,He:2026fourpointNMHV,Dixon:2026eightphi,He:2026eleven}.
However, even though many parts have been touched and examined, so far the elephant itself has not been identified, and a concrete definition of the periodic Wilson loop is still missing.
In particular, the weak-coupling prescriptions obscure gauge invariance and do not generalize systematically to higher loops, while the strong-coupling and integrability methods lack a concrete object to test against.

In this paper, we fill this gap by providing a concrete, manifestly gauge-invariant definition of the periodic Wilson loop on $\mathbb R^{1,3}/\mathbb Zq=\mathbb R^{1,2}\times S^1$ by compactifying along the direction of the total momentum $q$.
We identify the dual of form factors as the linear response of periodic Wilson loops to once-winding deformations of a particular background with flat-connection holonomy and complex scalar VEVs.
Our definition applies to general charge-$p$ half-BPS chiral super form factors at generic $q$.
We prove the duality at weak coupling at the integrand level in Lorentz harmonic chiral superspace~\cite{Chicherin:2016lhc}.
At strong coupling, we take the correspondence between external open strings and the periodic Wilson loop as given.
We show that bosonic and fermionic T-dualities map the holonomy and scalar VEV deformation to the axion--dilaton mode sourced by the chiral top component of the half-BPS multiplet.

For gauge group $SU(N)$, consider the charge-$p$ half-BPS operator $\mathcal O_p(y,T)=\tr[(T\cdot\phi(y))^p]/p$ with null $R$-polarization $T^I\in\mathbb C^6$.
For outgoing states in chiral on-shell superspace and the operator in chiral analytic superspace~\cite{2203.13019}, the color-ordered super form factor is~\cite{Brandhuber:2011tv,Penante:2014sza}
\begin{equation}
\begin{aligned}
\mathcal F_{p;n}(q,\eta,\gamma,T)
&=\int d^4y\,d^4\rho\,e^{-iq\cdot y+\gamma\vartheta}\\
&\quad\times\langle 1,\ldots,n|\mathcal T_p(y,\vartheta,T)|0\rangle.
\end{aligned}
\end{equation}
The total momentum and supermomentum of the external states are $P^{\rm ext}=\sum_i\lambda_i\tilde\lambda_i$ and $Q^{\rm ext}=\sum_i\lambda_i\eta_i$.
We normalize the form factor by the charge-two MHV tree:
\begin{equation}
F_{p;n,k}=\frac{\mathcal F_{p;n,k}}{\mathcal F_{2;n,0}^{\rm tree}},\quad\mathcal F_{2;n,0}^{\rm tree}\propto\frac{\delta^{4|8}(P^{\rm ext}-q\,|\,Q^{\rm ext}-\gamma)}{\langle12\rangle\langle23\rangle\cdots\langle n1\rangle}.
\end{equation}
Without loss of generality, we choose $T\cdot\phi=\mathrm Z:=(\phi^1+i\phi^2)/\sqrt2$, which corresponds to $\gamma^{\alpha A}=0$ for $A=1,2$.
The normalized N$^k$MHV form factor has Grassmann degree $2(p-2)+4k$, with $2\leq p\leq n$ and $0\leq k\leq n-p$~\cite{Basso:2023bwv}.
Appendix~\ref{app:analytic} gives our normalization and superspace conventions.

\section{Charge-2 MHV form factors}
\label{sec:mhv}

\definecolor{mhvBlue}{HTML}{006EFF}
\definecolor{mhvRed}{HTML}{EC2143}

The periodic Wilson loop prescription is best understood at one loop~\cite{Brandhuber:2010ad}.
Consider the infinitely extended fundamental Wilson line with repeated null edges $W[x_i,x_{i+1}]=\mathcal P\exp ig\int_{x_i}^{x_{i+1}} A_\mu dx^\mu$ with $x_{i+1}-x_i=p_i$ and $x_{i'}:=x_{i+n}=x_i+q$.
At one loop, we sum gluon exchange diagrams by selecting those between edges within one period (Fig.~\ref{fig:periodic}(a)),
\[
F_{2;n,0}=1-a\underbrace{\sum_{i=1}^n\sum_{j=i+1}^{i'-1}I_{\rm O}(i,j)}_{E}+O(a^2),
\]
where $a=\frac{g^2N}{16\pi^2}$ and $I_{\rm O}(i,j)$ is the gluon exchange diagram computed in Feynman gauge.
However, this prescription is unsatisfactory in two respects.
First, the form factor is gauge invariant, but computing $I_{\rm O}(i,j)$ in $R_\xi$ gauge leads to $\xi$-dependent results due to truncation to diagrams within one period.
It is not clear how to define the dual of form factors in a gauge-invariant way.
Second, at higher loops, selecting diagrams from those needed for the infinitely extended Wilson line no longer suffices.
For example, the two-loop prescription~\cite{Li:2024twoloop} requires both diagrams in Fig.~\ref{fig:periodic}(b,c), and it is not clear how to interpret the latter using ordinary Feynman rules.
\usetikzlibrary{decorations.pathmorphing}
\begin{figure}[ht]
\centering
\colorlet{periodicGray}{black!40}
\setlength{\abovecaptionskip}{4pt}
\tikzset{periodic panel/.style={y=.84cm, every node/.style={font=\footnotesize, inner sep=1.5pt}},
  edge/.style={black, line width=.8pt, postaction={decorate}, decoration={markings, mark=at position .46 with {\arrow{Stealth[length=1.9mm,width=1.4mm]}}}},
  gluon/.style={decorate, decoration={snake, amplitude=1.15pt, segment length=4.4pt, pre length=1pt, post length=1pt}},
  propagator/.style={gluon, mhvBlue, line width=.75pt},
  periodic image/.style={periodicGray}}
\newcommand{\periodicfigurecontour}{%
  \foreach \offset/\vertexprime in {0/{},2.8/{'}} {
    \begin{scope}[xshift=\offset cm]
      \draw[edge] (0,0) -- (.70,.90);
      \draw[edge] (.70,.90) -- (2,1.08);
      \draw[edge] (2,1.08) -- (2.8,0);
      \fill[black] (.70,.90) circle[radius=.9pt] (2,1.08) circle[radius=.9pt];
      \node[above left, inner sep=1pt] at (.70,.90) {$2\vertexprime$};
      \node[below left, inner sep=1pt, yshift=-1pt, xshift=1pt] at (2,1.08) {$3\vertexprime$};
    \end{scope}
  }
  \draw[black, line width=.6pt] (-.23,.31) -- (0,0) (5.6,0) -- (5.83,.30);
  \fill[black] (0,0) circle[radius=.9pt] (2.8,0) circle[radius=.9pt] (5.6,0) circle[radius=.9pt];
  \node[below, inner sep=1pt] at (0,0) {$1$};
  \node[above=4pt, inner sep=1pt] at (2.8,0) {$1'$};
  \node[below, inner sep=1pt] at (5.6,0) {$1''$};
  \node[left] at (-.24,.31) {$\cdots$};
  \node[right] at (5.84,.30) {$\cdots$};
}
\begin{tikzpicture}[periodic panel]
  \node at (-.14,1.18) {(a)};
  \coordinate (seam) at (2.8,0);
  \coordinate (source) at ($(0.70,.90)!.54!(2,1.08)$);
  \coordinate (near) at ($(seam)!.66!(3.50,.90)$);
  \coordinate (far) at ($(4.8,1.08)!.58!(5.6,0)$);

  \draw[black!60, densely dotted] (0,-.38) -- (0,-.56) (seam) -- (2.8,-.56);
  \draw[black!70, -{Stealth[length=1.5mm,width=1.15mm]}] (0,-.56) -- node[below] {$+q$} (2.8,-.56);

  \draw[gluon, black, line width=.75pt]
    (source) .. controls (1.75,2.77) and (6.04,1.16) .. (far) coordinate[pos=.5] (excluded midpoint);
  \draw[mhvRed, line width=1.35pt, line cap=round]
    ([xshift=-4.5pt,yshift=-4.5pt]excluded midpoint) -- ([xshift=4.5pt,yshift=4.5pt]excluded midpoint)
    ([xshift=-4.5pt,yshift=4.5pt]excluded midpoint) -- ([xshift=4.5pt,yshift=-4.5pt]excluded midpoint);
  \draw[propagator]
    (source) .. controls (1.57,-.74) and (4.10,-.18) .. (near);

  \periodicfigurecontour
  \fill (source) circle[radius=.9pt] (near) circle[radius=.9pt] (far) circle[radius=.9pt];
\end{tikzpicture}
\par\smallskip
\begin{tikzpicture}[periodic panel]
  \foreach \panel/\offset/\vertexlabelsep/\ucolor in {b/0/6pt/mhvBlue,c/-2.19/8pt/periodicGray} {
    \begin{scope}[yshift=\offset cm]
      \node at (-.14,1.18) {(\panel)};
      \periodicfigurecontour

      \coordinate (x) at ($(0,0)!.68!(.70,.90)$);
      \coordinate (y) at ($(2,1.08)!.64!(2.8,0)$);
      \coordinate (u) at (x |- 0,-.48);
      \coordinate (v) at (y |- 0,-.48);
      \coordinate (u image) at ($(u)+(2.8,0)$);
      \coordinate (v previous) at ($(v)-(2.8,0)$);
      \coordinate (v image) at ($(v)+(2.8,0)$);

      \foreach \shift/\linecolor/\pointcolor/\labelshift in {0/mhvBlue/black/{},2.8/periodicGray/{black!65}/{+q}} {
        \begin{scope}
          \coordinate (x copy) at ($(x)+(\shift,0)$);
          \coordinate (y copy) at ($(y)+(\shift,0)$);
          \coordinate (u copy) at ($(u)+(\shift,0)$);
          \coordinate (v copy) at ($(v)+(\shift,0)$);
          \draw[propagator, \linecolor] (x copy) -- (u copy) (y copy) -- (v copy);
          \draw[propagator, \linecolor] (u copy) .. controls +(.45,.40) and +(-.45,.40) .. (v copy);
          \if b\panel
            \draw[propagator, \linecolor] (u copy) .. controls +(.45,-.40) and +(-.45,-.40) .. (v copy);
          \fi
          \fill[\pointcolor] (x copy) circle[radius=.95pt] (y copy) circle[radius=.95pt];
          \fill[\linecolor] (v copy) circle[radius=.95pt];
          \node[below=\vertexlabelsep, \linecolor] at (v copy) {$v\labelshift$};
        \end{scope}
      }
      \fill[\ucolor] (u) circle[radius=.95pt];
      \node[below=\vertexlabelsep, \ucolor] at (u) {$u$};
      \if b\panel
        \fill[periodicGray] (u image) circle[radius=.95pt];
        \node[below=\vertexlabelsep, periodicGray] at (u image) {$u+q$};
      \else
        \draw[propagator, periodic image] (v previous) .. controls +(.27,-.37) and +(-.27,-.37) .. (u);
        \draw[propagator, periodic image] (v image) .. controls +(.20,-.28) and +(-.20,-.07) .. (5.79,-.75);
        \node[left, black!65] at (v previous) {$\cdots$};
        \node[right, black!65] at (5.79,-.75) {$\cdots$};
        \draw[propagator] (v) .. controls +(.27,-.37) and +(-.27,-.37) .. (u image);
        \draw[mhvBlue, line width=.8pt, fill=white] (u image) circle[radius=1.25pt];
        \node[below=\vertexlabelsep, mhvBlue] at (u image) {$u+q$};
      \fi
    \end{scope}
  }
\end{tikzpicture}
\caption{(a) The edge sum $i<j<i'$ includes the blue exchange and excludes the one marked with a red cross.
(b,c) Two diagrams needed for the two-loop ``periodic Wilson loop'', where (c) cannot arise from ordinary Feynman rules.
Light gray lines show periodic images.}
\label{fig:periodic}
\end{figure}
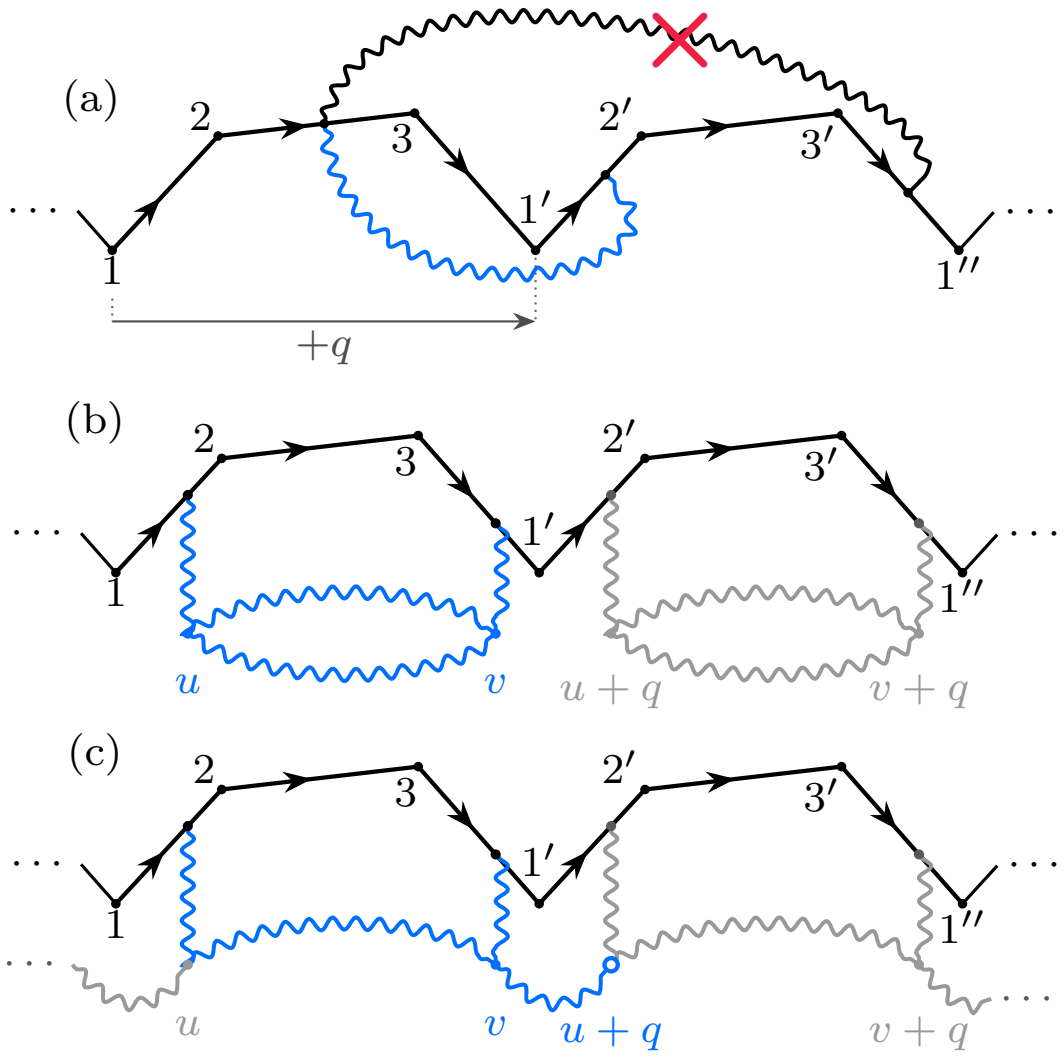
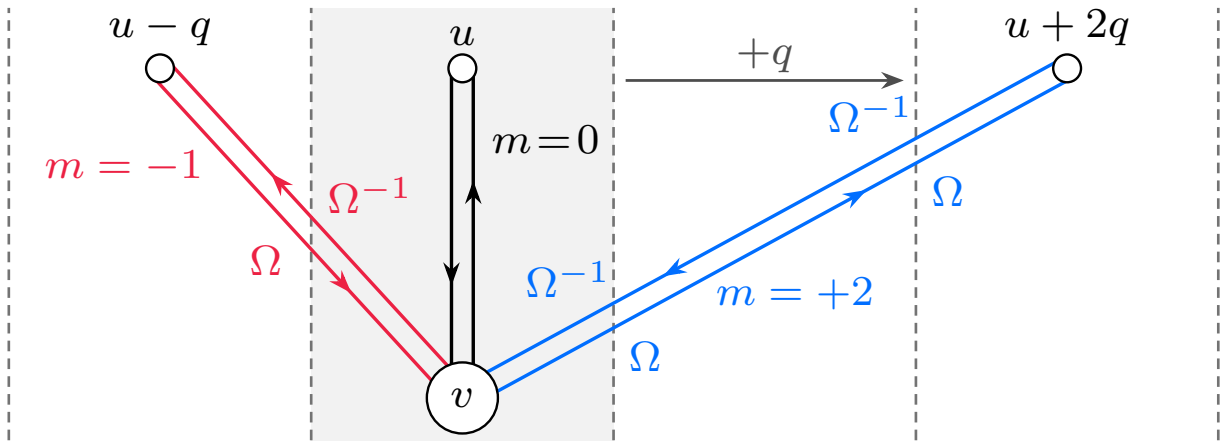
\begin{figure}[bt]
\centering
\setlength{\abovecaptionskip}{4pt}
\begin{tikzpicture}[
  seam/.style={black!55,line width=.5pt,dash pattern=on 2pt off 1.35pt},
  strand/.style={line width=.64pt},
  flow/.style={strand,postaction={decorate},decoration={markings,
    mark=at position #1 with {\arrow{Stealth[length=1.55mm,width=1.08mm]}}}},
  endpoint/.style={circle,fill=white,draw=black,line width=.45pt,minimum size=4.7mm,inner sep=0pt},
  every node/.style={font=\footnotesize,inner sep=1.2pt}
]
  \fill[black!5] (2,-.28) rectangle (4,2.58);
  \foreach \x in {0,2,...,8} \draw[seam] (\x,-.28) -- (\x,2.58);
  \draw[black!70,line width=.52pt,-{Stealth[length=1.5mm]}]
    (4.08,2.10) -- node[above] {$+q$} (5.92,2.10);
  \coordinate (v) at (3,0);
  \coordinate (minus) at (1,2.18);
  \coordinate (zero) at (3,2.18);
  \coordinate (plus) at (7,2.18);
  \foreach \target/\colour in {minus/mhvRed,zero/black,plus/mhvBlue} {
    \draw[flow=.66,\colour] ($(v)! .072cm!-90:(\target)$) -- ($(\target)! .072cm!90:(v)$);
    \draw[flow=.66,\colour] ($(\target)! .072cm!-90:(v)$) -- ($(v)! .072cm!90:(\target)$);
  }
  \node[endpoint] at (v) {$v$};
  \foreach \point/\lab in {minus/{u-q},zero/{u},plus/{u+2q}} {
    \fill[white,draw=black,line width=.45pt] (\point) circle[radius=.092];
    \node[above=3pt] at (\point) {$\lab$};
  }
  \node[mhvRed] at (2.39,1.34) {$\Omega^{-1}$};
  \node[mhvRed] at (1.70,.91) {$\Omega$};
  \foreach \x/\y in {4/.545,6/1.635} {
    \node[mhvBlue] at (\x-.30,\y+.24) {$\Omega^{-1}$};
    \node[mhvBlue] at (\x+.21,\y-.27) {$\Omega$};
  }

  \node[mhvRed] at (.76,1.53) {$m=-1$};
  \node at (3.55,1.71) {$m\!=\!0$};
  \node[mhvBlue] at (5.20,.69) {$m=+2$};
\end{tikzpicture}
\caption{Three images on $\mathbb R^{1,3}$ of an adjoint propagator on the quotient space.}
\label{fig:cover}
\end{figure}
\begin{figure}[t]
\centering
\setlength{\abovecaptionskip}{4pt}
\begin{tikzpicture}[x=.84cm,y=.76cm,
  boundary/.style={line width=.84pt,postaction={decorate},decoration={markings,mark=at position .554 with {\arrow{Stealth[length=1.8mm,width=1.3mm]}}}},
  strand/.style={mhvBlue,line width=.58pt,postaction={decorate},decoration={markings,mark=at position .78 with {\arrow{Stealth[length=1.45mm,width=1.06mm]}}}},
  propagator/.style={line width=.69pt,postaction={decorate},decoration={markings,mark=at position .73 with {\arrow{Stealth[length=1.65mm,width=1.2mm]}}}},
  cut/.style={mhvBlue,line width=.76pt,dash pattern=on 1.6pt off 1.1pt},
  group frame/.style={draw=black!38,fill=black!3,line width=.4pt,rounded corners=2pt},
  every node/.style={font=\footnotesize,inner sep=1.3pt}
]
  \newcommand{\mhvBoundary}{%
    \draw[boundary] (.17,-.902) -- (1.04,-.50) -- (1.04,.86) -- (-1.04,.86) -- (-1.04,-.50) -- (-.17,-.902);
  }
  \newcommand{\mhvCut}[1]{%
    \draw[cut] (0,#1) -- (0,-.94);
    \draw[mhvBlue,line width=.76pt,-{Stealth[length=1.55mm,width=1.2mm]}] (0,-.83) -- (0,-.94);
    \draw[mhvBlue,line width=.76pt,fill=white] (0,#1) circle[radius=.088];
  }
  \newcommand{\mhvExchangeArc}[3]{%
    \draw[#1] (#2,.86) .. controls (#2,#3) and ({-(#2)},#3) .. ({-(#2)},.86);
  }
  \newcommand{\mhvDistinctExchange}[1]{%
    \ifnum#1=0
      \draw[strand] (-1.04,.24) -- (1.04,.24);
      \draw[strand] (1.04,.12) -- (-1.04,.12);
      \node[mhvBlue] at (0,.48) {$\Omega^m$};
      \node[mhvBlue] at (0,-.24) {$\Omega^{-m}$};
    \else
      \draw[propagator] (-1.04,.18) -- (1.04,.18);
    \fi
    \fill (-1.04,.18) circle[radius=1.1pt]
           (1.04,.18) circle[radius=1.1pt];
    \node at (.77,-.13) {$x_a$};
    \node at (-.77,-.13) {$x_b$};
  }
  \newcommand{\mhvExchange}[1]{%
    \ifnum#1=0
      \mhvExchangeArc{strand}{-.475}{-.10}
      \mhvExchangeArc{strand}{.585}{-.26}
      \node[mhvBlue,font=\scriptsize] at (0,.53) {$\Omega^m$};
      \node[mhvBlue] at (0,-.36) {$\Omega^{-m}$};
    \else
      \mhvExchangeArc{propagator}{-.53}{-.18}
    \fi
    \fill (.53,.86) circle[radius=1.1pt] node[above=1pt] {$x_a$}
           (-.53,.86) circle[radius=1.1pt] node[above=1pt] {$x_b$};
  }
  \newcommand{\mhvTadpole}[1]{%
    \ifnum#1=0
      \draw[strand] (.102,.86) -- (.102,.367) arc[start angle=76,end angle=-256,radius=.42] -- (-.102,.86);
      \draw[strand] (0,.26) arc[start angle=90,end angle=450,radius=.31];
      \node[mhvBlue,font=\scriptsize] at (0,-.06) {$\Omega^m$};
      \node[mhvBlue,font=\scriptsize] at (0,-.64) {$\Omega^{-m}$};
      \node[mhvBlue,font=\scriptsize,right] at (.16,.56) {$\Omega^{m'}$};
      \node[mhvBlue,font=\scriptsize,left] at (-.055,.56) {$\Omega^{-m'}$};
    \else
      \draw[line width=.69pt] (0,.86) -- (0,.36);
      \draw[propagator] (0,.36) arc[start angle=90,end angle=450,radius=.39];
      \fill (0,.36) circle[radius=1.1pt] node[above left] {$y$};
    \fi
    \fill (0,.86) circle[radius=1.1pt] node[above=1pt] {$x$};
  }
  \input{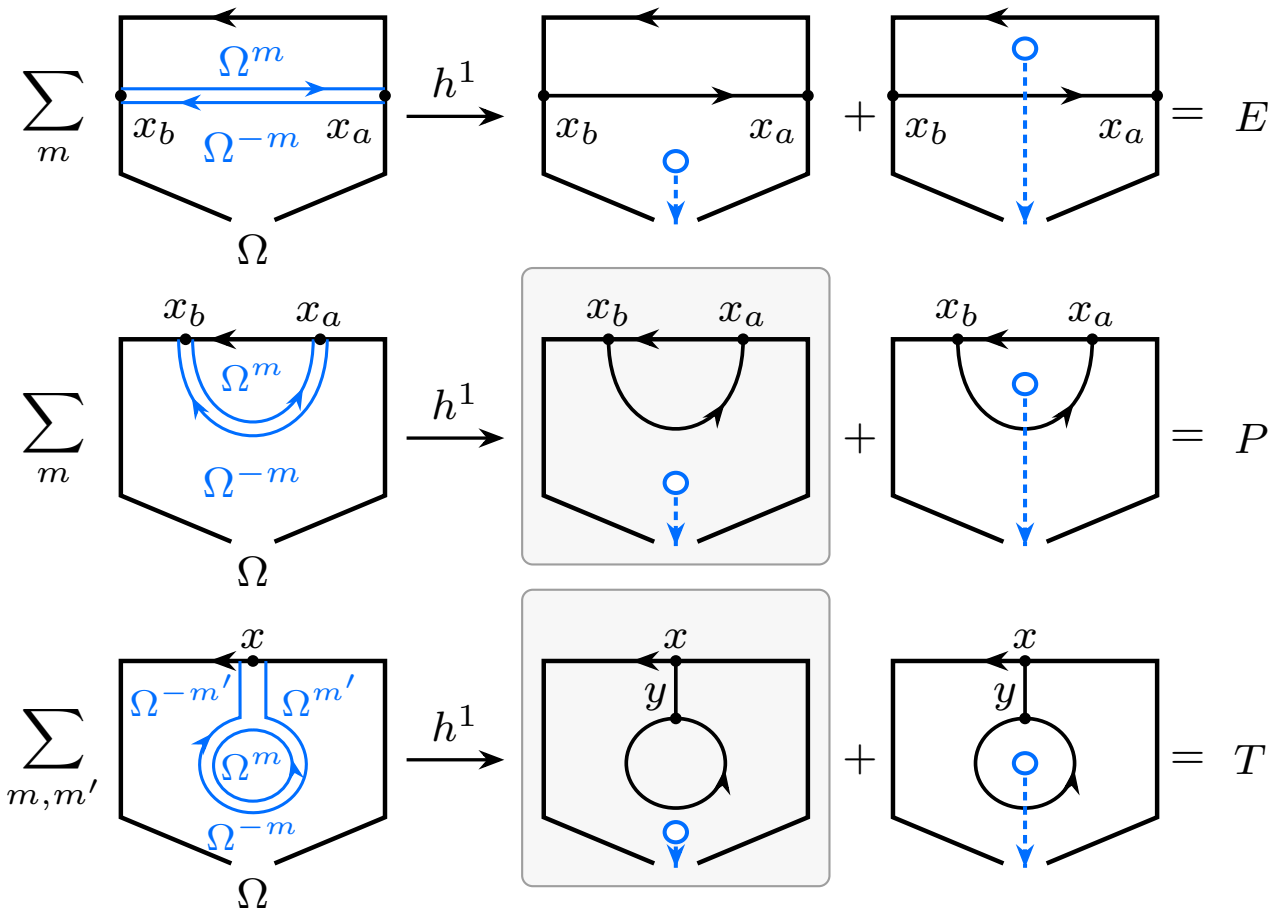}
  \mhvRow{0}{\mhvDistinctExchange}{\sum_m}{-.39}{.59}{E}
  \mhvRow[1]{-2.80}{\mhvExchange}{\sum_m}{-.39}{.47}{P}
  \mhvRow[1]{-5.60}{\mhvTadpole}{\sum_{m,m'}}{-.63}{-.03}{T}
\end{tikzpicture}
\caption{Puncturing exchange between distinct edges (top), exchange on a single edge (middle), and the tadpole (bottom).
The boxed terms are scaleless.
The winding tadpole $T$ has the indeterminate form $0\times\infty$ and requires regularization (Appendix~\ref{app:gauge}).}
\label{fig:puncture}
\end{figure}

Inspired by Fig.~\ref{fig:periodic}(c), we compactify the theory on $M_q=\mathbb R^{1,3}/\mathbb Zq$ and use null polygonal Wilson loops on the quotient space to construct a manifestly gauge-invariant candidate dual to the MHV form factor.
For simplicity, we assume $q$ is spacelike and treat other cases by analytic continuation.
The fermions satisfy periodic boundary conditions.
The classical vacua are specified by the holonomy $\Omega\in SU(N)$ around the compact direction and the scalar VEVs at transverse infinity.

We set the scalar VEVs to zero and parametrize the holonomy conjugacy class $\Omega\sim\mathop{\rm diag}(e^{i\phi_j})_{j=1}^N$ by the Fourier moments of its spectrum,
\[
\rho_w=\frac1N\tr\Omega^w=\frac1N\sum_{j=1}^N e^{iw\phi_j}
\ \xrightarrow{N\to\infty}\ \int e^{iw\phi}\,d\nu(\phi).
\]
Here $d\nu(\phi)$ denotes the spectral measure in the planar limit.
Let $W[\mathcal C]=N^{-1}\tr\,\mathcal P\exp ig\oint_{\mathcal C}A_{\alpha\dot\alpha}dx^{\alpha\dot\alpha}$ denote the fundamental Wilson loop along the null polygonal contour $\mathcal C$ which winds around the circle once.
Its expectation value vanishes in the uniform distribution background $d\nu_0(\phi)=d\phi/2\pi$.
Consider a small deviation from the uniform distribution with only the once-winding moments $\rho_1=\rho_{-1}=h$ turned on,
\[
d\nu_h(\phi)=(1+2h\cos\phi)\frac{d\phi}{2\pi},\qquad\rho_w=\delta_{w,0}+h\delta_{w,\pm1}.
\]
We propose that the normalized $\mathcal O_2$ MHV form factor is the linear response of $W[\mathcal C]$ to this deviation,
\begin{equation}
\label{eq:mhv-response}
F_{2;n,0}
=
\left.\langle W[\mathcal C]\rangle_{\nu_h}\right|_{h^1}.
\end{equation}
At tree level, $\langle W[\mathcal C]\rangle_{\nu_h}$ depends only on the winding number of $\mathcal C$, so $\langle W[\mathcal C]\rangle_{\nu_h}=\rho_1=h$ and its linear response is unity.
In general, we can derive a diagrammatic prescription for computing $\langle W[\mathcal C]\rangle_{\nu_h}|_{h^1}$ as follows.

We lift the contour to the cover $\mathbb R^{1,3}$ and use double-line notation.
A fundamental color line picks up $\Omega$ each time it crosses a seam between periods in the $+q$ direction and $\Omega^{-1}$ in the opposite direction (Fig.~\ref{fig:cover}).
In the planar double-line representation, the adjoint propagator on the quotient space reads
\[
K_\Omega(u,v)=\sum_{m\in\mathbb Z}K(u-v+mq)\,\Omega^m\otimes\Omega^{-m},
\]
where $K$ is the propagator on the cover.
For a massless scalar, $K(u-v+mq)\propto1/(u-v+mq)^2$.
Tracing the color lines around each face $f$ gives $\rho_{w_f}=N^{-1}\tr\Omega^{w_f}$, where $w_f$ counts the signed seam crossings along its boundary.
A general planar diagram contributes
\[
\sum_{\{m_e\}} G_{\{m_e\}}\prod_f\rho_{w_f},
\]
where $G_{\{m_e\}}$ denotes the diagram with cover-space propagators between winding images.
The two sides of each propagator contribute opposite windings, leaving only the total winding of $\mathcal C$ in the sum $\sum_f w_f=1$.
Since $\rho_w|_{h^1}=\delta_{w,\pm1}$, the coefficient of $h^1$ in $\langle W[\mathcal C]\rangle_{\nu_h}$ can only arise from terms with all $w_f=0$ but one, which must then be $+1$.
In all disk diagrams, the Wilson-loop boundary is oriented counterclockwise.
For each planar diagram, puncture each face in turn and draw a cut oriented from the puncture to a chosen seam on $\mathcal C$ (Fig.~\ref{fig:puncture}).
For a propagator directed from $v$ to $u$, its image label $m$ is the signed intersection number, counting $+1$ when the cut crosses the propagator from its left to its right and $-1$ for the reverse crossing.
Evaluate the diagram with cover-space propagators $K(u-v+mq)$.

At one loop, our prescription predicts the form factor in terms of three sums evaluated at gauge parameter $\xi$,
\[
F_{2;n,0}=1-a\big[E+P+T\big]+O(a^2),
\]
where $P$ sums the exchanges between edge $i$ and its image $i'$, and $T$ sums the tadpole contributions in the holonomy background.
In Feynman gauge, $P=T=0$, but both contributions are needed to cancel the gauge dependence of $E$ in a general $R_\xi$ gauge (Appendix~\ref{app:gauge}).
At two loops, our prescription agrees with Li's~\cite{Li:2024twoloop} (Appendix~\ref{app:li}).

\section{\texorpdfstring{Charge-$p$ N$^k$MHV form factors}{Charge-p N\string^kMHV form factors}}

In extending the charge-2 MHV result to N$^k$MHV form factors, we immediately encounter a difficulty.
$F_{2;n,k}$ starts to depend on fermionic variables $\eta,\gamma$.
However, while we can compactify the theory along the bosonic momentum $q$, it is not clear what it means to compactify it along a fermionic direction $\gamma$, because there is no known off-shell superspace formulation of the theory manifesting $\mathcal N=4$ supersymmetry~\cite{Chicherin:2016lhc}.
Fortunately, the antichiral Ward identity acts as a fermionic translation $\eta_i\mapsto\eta_i-\tilde\lambda_ib$, $\gamma\mapsto\gamma-qb$.
For generic $q^2\neq0$, we therefore have
\begin{equation}
\begin{gathered}
F_{2;n,k}(q,\eta,\gamma,T)=F_{2;n,k}(q,\widehat\eta,0,T),\\
\widehat\eta_i:=\eta_i-\tilde\lambda_iq^{-1}\gamma,
\end{gathered}
\label{eq:ff-ward}
\end{equation}
where $(q^{-1})_{\dot\alpha\alpha}$ is the matrix inverse of $q^{\alpha\dot\alpha}$.
Since $\gamma=0$ corresponds to choosing $\mathcal L=Q^4\mathcal O_2$ as the operator, without loss of generality we need only consider the chiral Lagrangian form factor with shifted external kinematics.

We can now safely consider super Wilson loops on the quotient space $M_q$.
Following~\cite{Caron-Huot:2010ryg,Mason:2010yk}, we supersymmetrize the bosonic Wilson loop
\begin{equation}
W_{\rm s}[\widehat{\mathcal C}]=\frac1N\tr\!\left(\mathcal P\exp ig\oint_{\widehat{\mathcal C}}\mathcal A\right),
\label{eq:weak-superloop}
\end{equation}
where $\widehat{\mathcal C}$ is the lift of $\mathcal C$ to chiral superspace with $\widehat\theta_i=\sum_{j<i}\lambda_j\widehat\eta_j$, and the on-shell recursion for the superconnection $\mathcal A$ can be found in Appendix~\ref{app:super}.
Following Eq.~\eqref{eq:mhv-response}, we propose
\begin{equation}
F_{2;n,k}=
\frac{1}{(4a)^k}
 \left.\langle W_{\rm s}[\widehat{\mathcal C}]\rangle_{\nu_h}
 \right|_{h^1\widehat\eta^{4k}}.
\label{eq:weak-super-response}
\end{equation}

What about the case $q^2=0$, where our construction fails because $q^{\alpha\dot\alpha}=\lambda_q^\alpha\tilde\lambda_q^{\dot\alpha}$ is not invertible?
Unlike MHV form factors, charge-2 N$^k$MHV form factors can diverge logarithmically in the limit $q^2\to0$, as illustrated by the one-loop 4-point NMHV result~\cite{Bianchi:2018rrj}.
However, the divergence is proportional to $\langle\lambda_q\gamma^3\rangle\langle\lambda_q\gamma^4\rangle$ and vanishes in the special case where $\gamma^{\alpha A}=\lambda_q^\alpha\kappa^A$.
Interestingly, our construction extends naturally to this special case, with
\begin{equation}
 \widehat\eta_i=\eta_i-\tilde\lambda_ib,\quad\text{where }\tilde\lambda_qb=\kappa.
\end{equation}
We can choose $b=\tilde\xi\kappa/[\tilde\lambda_q\tilde\xi]$ for any $\tilde\xi_{\dot\alpha}$ with $[\tilde\lambda_q\tilde\xi]\ne0$.

Just as the null polygonal Wilson loop provides a geometric explanation of the dual conformal invariance (DCI) of (divergence-subtracted) amplitudes, our construction explains the emergence of directional dual conformal invariance (DDCI) of MHV~\cite{Lin:2021lqo} and special super form factors~\cite{He:2026fourpointNMHV}.
In $\mathbb R^{1,3}$, an infinitesimal special conformal transformation along $q$ generates
\begin{equation}
\begin{aligned}
\delta x=x\bar qx
&\implies\delta(x+q)-\delta x=q^2(2x+q),\\
\delta\theta=x\bar q\theta
&\implies\delta\theta(x+q)-\delta\theta(x)=q^2\theta,
\end{aligned}
\label{eq:weak-ddci}
\end{equation}
where $\bar q_{\dot\alpha\alpha}=\epsilon_{\alpha\beta}\epsilon_{\dot\alpha\dot\beta}q^{\beta\dot\beta}$ so the period $q$ is preserved when $q^2=0$ and the transformation becomes a symmetry transformation on $M_q$.
Since the null polygonal super Wilson loop is conformally invariant and the flat background holonomy is topological, $\langle W_{\rm s}[\widehat{\mathcal C}]\rangle_{\nu_h}$ is classically invariant.
The symmetry holds for divergence-subtracted form factors because the uncompactified Wilson loop dual to amplitudes is dual conformally invariant and the local cusp divergence is unaffected by the spacetime compactification.

We now turn to charge-$p$ form factors, where the normalized $F_{p;n,k}$ has $R$-charge $r=p-2$.
To match the $R$-charge on the Wilson loop side, we turn on a holomorphic VEV $\mathrm Z_\infty$ at transverse infinity for the complex scalar $\mathrm Z$ that defines $\mathcal O_p$.
Write $\mathrm Z_\infty\sim z\mathop{\rm diag}(e^{i\psi_j})_{j=1}^N$ in the same basis as $\Omega$.
We consider the joint spectral density
\begin{equation}
d\nu_{h,r}=(1+2h\cos(\phi+r\psi))\,\frac{d\phi\,d\psi}{(2\pi)^2}.
\label{eq:weak-spectrum}
\end{equation}
This gives $N^{-1}\tr(\Omega \mathrm Z_\infty^r)=hz^r$.
For generic $q^2\neq0$, we propose
\begin{equation}
F_{p;n,k}=
\frac{1}{(2g^2)^r(4a)^k}\left.\langle W_{\rm s}[\widehat{\mathcal C}]\rangle_{\nu_{h,r}}
\right|_{h^1z^r\widehat\eta^{2r+4k}}.
\label{eq:weak-response}
\end{equation}
For example, at tree level on this flat holomorphic background, the MHV case corresponds to choosing the lowest nonzero Grassmann components of the superconnection,
\begin{equation}
    \begin{aligned}
        \oint_{\widehat{\mathcal C}}dx^{\alpha\dot\alpha}\mathcal A_{\alpha\dot\alpha}&=\oint_{\widehat{\mathcal C}}dx^{\alpha\dot\alpha}A_{\alpha\dot\alpha},\\
        \oint_{\widehat{\mathcal C}}d\widehat\theta^{\alpha A}\mathcal A_{\alpha A}&=\frac12\oint_{\widehat{\mathcal C}}d\widehat\theta^{\alpha A}\widehat\theta_\alpha^B\left.\mathcal W_{AB}\right|_{\theta=0}.
    \end{aligned}
\end{equation}
For our $R$-polarization, $\left.\mathcal W_{12}\right|_{\theta=0}=\Phi^{12}=\sqrt2\,\mathrm Z_\infty$ on this background.
At tree level, we immediately get
\begin{equation}
\langle W_{\rm s}[\widehat{\mathcal C}]\rangle^{(0)}_{\nu_{h,r}}=\frac1N\tr\!\left(\Omega e^{\mathrm Z_\infty S}\right),
\label{eq:weak-flat}
\end{equation}
where
\[
    \frac{S}{i\sqrt2\,g}=\sum_{j<i}\int_i^{i+1}dt\,\langle ij\rangle\widehat\eta_i^1\widehat\eta_j^2=-\sum_{i<j}\langle ij\rangle\widehat\eta_i^1\widehat\eta_j^2,
\]
with the last equality following from $\sum_i\lambda_i\widehat\eta_i=0$.
This leads to the expected result~\cite{Basso:2023bwv},
\begin{equation}
F_{p;n,0}^{(0)}=\frac{1}{(2g^2)^r}\frac{S^r}{r!}.
\label{eq:weak-tree}
\end{equation}
For $q^2=0$, the DDCI transformation in Eq.~\eqref{eq:weak-ddci} sends the constant scalar VEV to a position-dependent profile, which explains the absence of DDCI in charge-$p$ MHV form factors when $p>2$~\cite{Basso:2024hlx}.

We can of course extend the punctured Feynman rules from \hyperref[sec:mhv]{the preceding section} to charge-$p$ N$^k$MHV form factors.
In practice, it is easier to compute the loop integrand of $\langle W_{\rm s}[\widehat{\mathcal C}]\rangle_{\nu_{h,r}}|_{h^1z^r}$ by adapting the Lorentz harmonic chiral (LHC) superspace Feynman rules to account for the holonomy and scalar VEV in the quotient space.
After taking the planar dual of the diagrams, we find that the resulting effective Feynman rules are identical to the MHV diagram rules used for computing form factors~\cite{Brandhuber:2011tv,Penante:2014sza}.
This proves the form-factor / periodic Wilson-loop duality at weak coupling at the integrand level.
We sketch the strategy of proof in Appendix~\ref{app:lhc}.

\section{Strong coupling}
\label{sec:strong}

As for scattering amplitudes~\cite{Alday:2007hr,BM:fermionic}, T-duality maps the external open strings of a form factor to a null polygon winding once around the quotient~\cite{Li:2024twoloop,Alday:FF,Maldacena:FF,Gao:FF}.
We take this probe correspondence as given.
At fixed probe data, varying the background to linear order amounts to inserting the corresponding closed-string state in the open-string amplitude.
We therefore focus on the duality of the vacuum.

Without loss of generality, we consider the $\gamma=0$ form factors with the operator being the chiral top component $\mathcal L_p=\mathcal T_p|_{\vartheta^4}$.
In the supergravity limit, the corresponding closed-string state is an axion--dilaton mode, with $\tau=C_0+i e^{-\Phi}$ and $\bar\tau=C_0-i e^{-\Phi}$~\cite{Green:chiral}.
The chiral insertion holds $\bar\tau$ fixed, so the mode linearized about $\Phi=0$ has polarization $(1,-i)$ in $(\Phi,C_0)$ for every $p$.
For $p=2$, its bulk-to-boundary propagator in the Poincar\'e patch at depth $\rho$ is
\begin{equation}
 f_0(y,\rho)=e^{-iq\cdot y}\frac{(|q|\rho)^2}{2}K_2(|q|\rho).
 \label{eq:strong-f0}
\end{equation}

On the Wilson loop side, $N$ color D3-branes wrapping a circle of fixed length $|q|$ give low-energy SYM on $M_q$ with holonomy $\Omega$.
We T-dualize this vacuum, including the scalar VEVs, to recover the form-factor source.
The local supergravity fields of the AdS quotient are insensitive to $\Omega$, so their Buscher dual gives uniformly smeared D2-branes on the dual circle~\cite[Sec.~10.4.2]{Johnson:Dbranes} and lacks the $-q$ harmonic.
We therefore dualize the D3 open-string boundary conditions before taking the decoupling limit of the localized D2-branes.

The holonomy shifts the circle momentum of an $ij$ open string to $(2\pi m+\phi_j-\phi_i)/|q|$, which $T_\parallel$ maps to the separation of its Dirichlet endpoints in units of $2\pi\alpha'$~\cite{Pesando:branes}.
$T_\parallel$ preserves the transverse positions and gives the dual period $L=2\pi/|q|$.
For the $\mathrm Z$ polarization chosen above, use the independent coordinates $X_\pm=(X^1\pm iX^2)/\sqrt2$ on the complexified transverse space.
The D2 centers are at $y_\parallel=\phi/|q|$ and $(X_+,X_-)=(gze^{i\psi},0)$, with the other transverse components zero.
Their density is $d\nu_{h,r}$ in Eq.~\eqref{eq:weak-spectrum}, with $r=p-2\geq0$.

Write $\mathbf X=\rho\mathbf n$ with $\mathbf n\in S^5$.
In the decoupling limit, a single D2-brane at $(\phi/|q|,\mathbf 0)$ on the cover has string-frame metric
\begin{equation}
\begin{aligned}
 H_\phi&=\frac{3L}{4N}\big[\mathbf X^2+(y_\parallel-\phi/|q|)^2\big]^{-5/2},\\
 ds_{2,\phi}^2&=H_\phi^{-1/2}ds_{\rm wv}^2+H_\phi^{1/2}(dy_\parallel^2+d\mathbf X^2).
\end{aligned}
\label{eq:strong-d2-wave}
\end{equation}
For parallel BPS D2-branes the field equations reduce to a linear Poisson equation in the seven transverse directions, so the individual harmonic functions add~\cite[Eq.~(10.40)]{Johnson:Dbranes}.
Summing over the translated centers and their images gives
\[
\begin{aligned}
 H&=N\int d\nu_{h,r}\sum_{m\in\mathbb Z}\left.H_\phi(y_\parallel+mL,\mathbf X)\right|_{X_+\to X_+-gze^{i\psi}}\\
 &=N\int d\nu_{h,r}\,e^{ze^{i\psi}D}\sum_{m\in\mathbb Z}H_\phi(y_\parallel+mL,\mathbf X),
\end{aligned}
\]
where $D=-g\partial_{X_+}$ generates the transverse displacement at fixed $X_-$ and $X^{3,\ldots,6}$.
Since the external open strings carry total momentum $q$, momentum conservation selects the $-q$ harmonic of the T-dual background.
The resulting phase $e^{i\phi}$ pairs with the density perturbation to select the $z^r e^{ir\psi}$ term of the translation at fixed $\rho>0$,
\[
 H_{-q}\big|_{h^1z^r}=\frac{D^r}{r!}\left(e^{-iq\cdot y}\frac{|q|^2}{2\rho^2}K_2(|q|\rho)\right).
\]
Since $\partial_{X_+}\rho=X_-/\rho$, each application of $D$ raises the Bessel index by one and supplies a factor of $g|q|X_-/\rho$.
With $Y_r=(X_-/\rho)^r$, the kernel normalized to a unit boundary source is
\[
 \frac{H_{-q}|_{h^1z^r}}{(2g)^r(r+1)}=e^{-iq\cdot y}Y_r\frac{|q|^{r+2}K_{r+2}(|q|\rho)}{2^{r+1}(r+1)!\rho^2}\equiv\rho^{-4}f_r.
\]
The total string-frame metric, dilaton and Ramond--Ramond potential are
\[
\begin{gathered}
 ds_2^2=\left.ds_{2,\phi}^2\right|_{H_\phi\to H},\quad e^{\Phi_2}=H^{1/4},\\
 C_3=cH^{-1}d\widetilde u_1\wedge d\widetilde u_2\wedge d\widetilde u_3,
\end{gathered}
\]
where $\widetilde u$ denotes the D2 worldvolume coordinates and $ds_{\rm wv}^2=d\widetilde u^2$.
The phase $c$ is fixed by the D3 orientation and the continuation of time.
Applying the Buscher rules for three bosonic T-dualities along the worldvolume directions~\cite{Sfetsos:canonical} followed by eight fermionic T-dualities~\cite{BM:fermionic} gives
\begin{equation}
 e^\Phi=\rho^4H,\qquad C_0=i(e^{-\Phi}-1).
 \label{eq:strong-return}
\end{equation}
At $h=0$, averaging over $\psi$ removes every positive power of $z$, leaving $H=\rho^{-4}$.
At linear order about this background, Eq.~\eqref{eq:strong-return} shows that T-duality multiplies the $H$ harmonic by $\rho^4$ to give the dilaton harmonic.
\begin{equation}
\begin{aligned}
 \frac{\Phi_{-q}|_{h^1z^r}}{(2g)^r(r+1)}&=f_r,\\
 (C_0)_{-q}|_{h^1z^r}&=-i\Phi_{-q}|_{h^1z^r}.
\end{aligned}
\label{eq:strong-propagator}
\end{equation}
This gives the expected Kaluza-Klein (KK) mode of the axion--dilaton bulk-to-boundary propagator for $\mathcal L_p$, with $\Phi_{-q}|_{h^1}=f_0$ for $r=0$.

\section{Discussion}

In this Letter, we defined a gauge-invariant super Wilson loop that winds once around the quotient $\mathbb R^{1,3}/\mathbb Zq$ as the dual to super form factors.
The quotient $x\sim x+q$ closes the contour automatically, manifesting gauge invariance, and the choice of vacuum deformation selects the form factor.
We proved the duality at weak coupling at the integrand level in Lorentz harmonic chiral superspace.
We also provided a strong-coupling argument in which bosonic and fermionic T-dualities map this linearized vacuum deformation to the axion--dilaton KK mode sourced by the half-BPS operator.

With our definition, the form-factor / periodic Wilson-loop duality can now be tested from both sides independently.
For example, one can compute the periodic Wilson loop dual to minimal form factors and extract flux-tube OPE data from collinear limits.
It would be interesting to understand the appearance of the octagon kernel~\cite{Basso:2023bwv} from the scalar VEVs dual to the KK tower of half-BPS operators, and explore its relation to the octagon of half-BPS correlators~\cite{Coronado:2018cxj,Kostov:2019stn}.
Also, at $q^2=0$, one could study the full fermionic dependence by defining a super Wilson loop on the quotient of $\mathbb R^{1,3|8}$ by $(x,\theta)\sim(x+q,\theta+\gamma)$.
Although charge-2 N$^k$MHV form factors can have $\log(q^2)$ divergences, we find that such logarithms are suppressed by powers of $q^2$ in the NMHV component obtained by parity and an $SU(4)$ rotation from the two-loop four-point $\mathcal O_3$ result of Ref.~\cite{Guo:2021fourpoint}, leaving a finite $q^2\to0$ limit.
We leave the explanation of this difference for future work.

Our work also opens up many possibilities to study more general objects defined in $\mathcal N=4$ SYM on the compactified spacetime.
For starters, it would be nice to extend the triality between squared amplitudes, adjoint Wilson loops, and half-BPS correlators to the quotient space.
This is likely to explain the hidden permutation symmetry of squared form factor integrands~\cite{He:squared} through a study of half-BPS correlators on the quotient space.
In~\cite{Ben-Israel:2018ckc}, the authors proposed to identify the dual of next-to-planar amplitudes with two periodic Wilson lines on the same quotient space.
This motivates studying multiple Wilson loops on the quotient, building on recent work on multiple Wilson loops in $\mathbb R^{1,3}$~\cite{Drummond:multiple}.

\begin{acknowledgments}
\paragraph{Acknowledgments.}
This work was supported in part by the US Department of Energy under contract DE-SC0010010 Task F.
OpenAI Codex (GPT-6.2-sol and GPT-6.3-astra) assisted with drafting and editing the manuscript, preparing figures, and performing parts of the analysis and checks.
\end{acknowledgments}

\clearpage
\onecolumngrid
\setcounter{page}{1}
\renewcommand{\thepage}{S\arabic{page}}
\begin{center}
  {\large\bfseries Supplemental Material for\par}
  {\large\bfseries \papertitle\par}
  \medskip
  \paperauthor
\end{center}

\appendix
\setcounter{secnumdepth}{1}
\section{Conventions}
\label{app:analytic}

\subsection{Spacetime}

Minkowski signature $(+,-,-,-)$.
In dimensional reduction, $d=4-2\epsilon$ and $g_d=\mu^\epsilon g$.
For two-valued indices $\alpha,\dot\alpha,a,\dot a$,
\begin{gather*}
 \epsilon_{12}=-\epsilon^{12}=1,\qquad v_\alpha=\epsilon_{\alpha\beta}v^\beta,\qquad v^\alpha=\epsilon^{\alpha\beta}v_\beta,\qquad
 \langle u v\rangle=u^\alpha v_\alpha,\qquad [u v]=u^{\dot\alpha}v_{\dot\alpha}.
\end{gather*}
We use the Pauli matrices $\boldsymbol\sigma$ and lower both spinor indices from the left,
\begin{gather*}
 (\sigma_\mu)^{\alpha\dot\alpha}=(\mathbf1_2,\boldsymbol\sigma)^{\alpha\dot\alpha},\qquad
 x^{\alpha\dot\alpha}=(\sigma_\mu)^{\alpha\dot\alpha}x^\mu,\qquad
 x^\mu=\tfrac12(\sigma^\mu)_{\alpha\dot\alpha}x^{\alpha\dot\alpha},\\
 x^2=\det(x^{\alpha\dot\alpha})=\tfrac12 x^{\alpha\dot\alpha}x_{\alpha\dot\alpha},\qquad
 \partial_{\alpha\dot\alpha}=\frac{\partial}{\partial x^{\alpha\dot\alpha}}=\tfrac12(\sigma^\mu)_{\alpha\dot\alpha}\partial_\mu .
\end{gather*}
Odd derivatives act from the left.

\subsection{R-symmetry}

With $\epsilon_{1234}=\epsilon^{1234}=1$, the vector of $SO(6)$ maps to the antisymmetric representation of $SU(4)$ by
\begin{gather*}
 \phi_{AB}=\Sigma^I_{AB}\phi^I,\qquad \phi^{AB}=\bar\Sigma^{I\,AB}\phi^I,\qquad
 \phi^I=\tfrac12\bar\Sigma^{I\,AB}\phi_{AB}=\tfrac12\Sigma^I_{AB}\phi^{AB},\\
 \bar\Sigma^{I\,AB}=(\Sigma^I_{AB})^*=\tfrac12\epsilon^{ABCD}\Sigma^I_{CD},\qquad
 \tfrac12\bar\Sigma^{I\,AB}\Sigma^J_{AB}=\delta^{IJ},\qquad \sum_I\Sigma^I_{AB}\Sigma^I_{CD}=\epsilon_{ABCD}.
\end{gather*}
\begin{align*}
 \sqrt2\,\Sigma^1&=\begin{pmatrix}0&1&0&0\\-1&0&0&0\\0&0&0&1\\0&0&-1&0\end{pmatrix},&
 \sqrt2\,\Sigma^3&=\begin{pmatrix}0&0&1&0\\0&0&0&-1\\-1&0&0&0\\0&1&0&0\end{pmatrix},&
 \sqrt2\,\Sigma^5&=\begin{pmatrix}0&0&0&1\\0&0&1&0\\0&-1&0&0\\-1&0&0&0\end{pmatrix},\\
 \sqrt2\,\Sigma^2&=i\begin{pmatrix}0&-1&0&0\\1&0&0&0\\0&0&0&1\\0&0&-1&0\end{pmatrix},&
 \sqrt2\,\Sigma^4&=i\begin{pmatrix}0&0&1&0\\0&0&0&1\\-1&0&0&0\\0&-1&0&0\end{pmatrix},&
 \sqrt2\,\Sigma^6&=i\begin{pmatrix}0&0&0&1\\0&0&-1&0\\0&1&0&0\\-1&0&0&0\end{pmatrix}.
\end{align*}

\subsection{\texorpdfstring{$\mathcal N=4$}{N=4} super Yang--Mills theory}

We use the shorthand $\Phi_{AB}=\sqrt2\,\phi_{AB}$.
Our gauge-field and covariant-derivative conventions are
\begin{gather*}
 A_{\alpha\dot\alpha}=\tfrac12(\sigma^\mu)_{\alpha\dot\alpha}A_\mu,\qquad
 \nabla_\mu=\partial_\mu-igA_\mu,\qquad \nabla_\mu X=\partial_\mu X-ig[A_\mu,X]\quad\text{in the adjoint},\\
 \nabla_{\alpha\dot\alpha}=\tfrac12(\sigma^\mu)_{\alpha\dot\alpha}\nabla_\mu,\qquad
 F_{\mu\nu}=\partial_\mu A_\nu-\partial_\nu A_\mu-ig[A_\mu,A_\nu].
\end{gather*}
The canonically normalized Minkowski action is
\begin{equation}
 \label{eq:app-minkowski}
 \begin{aligned}
 S_{\rm M}=\int d^4x\,\tr\Big\{&
 -\tfrac12 F_{\mu\nu}F^{\mu\nu}+\nabla_\mu\phi^I\nabla^\mu\phi^I
 +4i\psi_{\alpha A}\nabla^{\alpha\dot\alpha}\bar\psi_{\dot\alpha}^A\\
 &+2ig\big(\Phi^{AB}\psi^\alpha_A\psi_{\alpha B}
 -\Phi_{AB}\bar\psi^{\dot\alpha A}\bar\psi_{\dot\alpha}^B\big)
 +\tfrac{g^2}{2}[\phi^I,\phi^J][\phi^I,\phi^J]\Big\}.
 \end{aligned}
\end{equation}

\subsection{Analytic superspace and half-BPS operators}

For a nonzero complex null $R$-symmetry polarization $T^I$, we define the charge-$p$ half-BPS operator by
\[
 \mathcal O_p(y,T)=\tfrac1p\tr[(T\cdot\phi(y))^p],\qquad p\ge2.
\]

In the analytic patch~\cite{2203.13019}, we use $t^a{}_{\dot b}$ as local coordinates for the polarization direction $T$.
We split $A=(a,\dot a)$, with $a=1,2$ labeling the first two entries and $\dot a=\dot1,\dot2$ the last two.
We choose the frame
\begin{equation}
 U=\begin{pmatrix}t\\ \mathbf1_2\end{pmatrix},\qquad
 V=\begin{pmatrix}\mathbf1_2\\0\end{pmatrix},\qquad
 (V,U)^{-1}=\begin{pmatrix}N\\H\end{pmatrix}
 =\begin{pmatrix}\mathbf1_2&-t\\0&\mathbf1_2\end{pmatrix}.
 \label{eq:analytic-frame}
\end{equation}
The polarization representative in this patch is
\[
 T^{AB}=\bar\Sigma^{I\,AB}T^I=U^A{}_{\dot1}U^B{}_{\dot2}-U^A{}_{\dot2}U^B{}_{\dot1}.
\]
The shortening conditions are
\[
 N^a{}_A Q^{\alpha A}\cdot\mathcal O_p=0,\qquad
 U^A{}_{\dot a}\bar Q^{\dot\alpha}{}_A\cdot\mathcal O_p=0.
\]
With chiral and antichiral odd coordinates $\rho_{\alpha\dot a}$ and $\bar\rho^a{}_{\dot\alpha}$, the full analytic multiplet in this frame is
\begin{equation}
 \mathcal T_p(y,\rho,\bar\rho,t)
 =\exp\!\left(\rho_{\alpha\dot a}H^{\dot a}{}_A Q^{\alpha A}
       +\bar\rho^a{}_{\dot\alpha}V^A{}_a\bar Q^{\dot\alpha}{}_A\right)
       \cdot\mathcal O_p(y,T).
 \label{eq:analytic-superfield}
\end{equation}

Setting the antichiral coordinates to $\bar\rho=0$ in Eq.~\eqref{eq:analytic-superfield} gives the chiral subspace at fixed $y,t$,
\begin{equation*}
 \mathcal T_p(y,\vartheta,T)=\mathcal T_p(y,\rho,0,t)
 =e^{\vartheta_{\alpha A}Q^{\alpha A}}\cdot\mathcal O_p(y,T),\qquad
 \rho_{\alpha\dot a}=\vartheta_{\alpha A}U^A{}_{\dot a},\qquad \vartheta_{\alpha A}=\rho_{\alpha\dot a}H^{\dot a}{}_A.
\end{equation*}

\subsection{Chiral super form factors}

For an outgoing leg with momentum $p_i^{\alpha\dot\alpha}=\lambda_i^\alpha\tilde\lambda_i^{\dot\alpha}$ and four odd coordinates $\eta_i^A$, the on-shell superfield is~\cite{Brandhuber:2011tv}
\begin{equation}
 \mathcal A_i(\eta_i)=g_i^++\eta_i^A f_{i,A}
 +\tfrac12\eta_i^A\eta_i^B s_{i,AB}
 +\tfrac1{3!}\epsilon_{ABCD}\eta_i^A\eta_i^B\eta_i^C\bar f_i^D
 +\eta_i^1\eta_i^2\eta_i^3\eta_i^4 g_i^-.
 \label{eq:analytic-on-shell}
\end{equation}
The chiral Fourier transform is
\begin{equation*}
 \mathcal F_{p;n}(q,\eta,\gamma,T)=\int d^4y\,d^4\rho\,e^{-iq\cdot y+\gamma\vartheta}\langle1,\ldots,n|\mathcal T_p(y,\rho,0,t)|0\rangle.
\end{equation*}
Here $\gamma\vartheta=\gamma^{\alpha A}\vartheta_{\alpha A}$ and the odd Fourier variable satisfies $N^a{}_A\gamma^{\alpha A}=0$.
With $P^{\rm ext}=\sum_i p_i$ and $Q^{\rm ext}=\sum_i\lambda_i\eta_i$, our MHV tree normalization is~\cite{Brandhuber:2011tv,Basso:2023bwv}
\begin{equation}
 \mathcal F_{2;n,0}^{\rm tree}=\mathcal F_{2;n,0}^{(0)}
 =(-i\sqrt2\,g)^{n-2}(2\pi)^4\delta^4(P^{\rm ext}-q)
 \frac{\delta^{0|8}(Q^{\rm ext}-\gamma)}{\langle12\rangle\langle23\rangle\cdots\langle n1\rangle}.
 \label{eq:weak-stripped}
\end{equation}
For any Grassmann-odd $b$ preserving the chiral subspace (i.e., satisfying $Nb=0$), the Ward identities are
\begin{equation}
 (Q^{\rm ext}-\gamma)\mathcal F_{p;n}=0,\qquad
 b_{\dot\alpha}^A\left(\sum_i\tilde\lambda_i^{\dot\alpha}\frac{\partial}{\partial\eta_i^A}+q^{\alpha\dot\alpha}\frac{\partial}{\partial\gamma^{\alpha A}}\right)\mathcal F_{p;n}=0 .
 \label{eq:analytic-antichiral}
\end{equation}
The antichiral Ward identity implies that the form factor is invariant under the simultaneous shifts $\eta_i^A\mapsto\eta_i^A-\tilde\lambda_i^{\dot\alpha}b_{\dot\alpha}^A$ and $\gamma^{\alpha A}\mapsto\gamma^{\alpha A}-q^{\alpha\dot\alpha}b_{\dot\alpha}^A$.
If $b$ also satisfies $qb=\gamma$, these shifts give
\[
 F_{p;n,k}(q,\eta,\gamma,T)=F_{p;n,k}(q,\widehat\eta,0,T),\qquad
 \widehat\eta_i^A=\eta_i^A-\tilde\lambda_i^{\dot\alpha}b_{\dot\alpha}^A.
\]

\subsection{Chiral super Wilson loops}
\label{app:super}

Later insertions act from the left.
\begin{equation}
 \mathcal A_s=\dot x^{\alpha\dot\alpha}\mathcal A_{\alpha\dot\alpha}+\dot\theta^{\alpha A}\mathcal A_{\alpha A},\qquad
 \partial_{\alpha A}=\frac{\partial}{\partial\theta^{\alpha A}},\qquad
 \nabla_{\alpha M}=\partial_{\alpha M}-ig\mathcal A_{\alpha M},\qquad M=\dot\alpha,A .
\end{equation}
In fermionic radial gauge $\theta^{\alpha A}\mathcal A_{\alpha A}=0$~\cite{Beisert:2015jxa}, the initial data in the ordered frame dual to the local $SU(4)_R$ frame are
\begin{equation}
 \left.(\mathcal A_{\alpha\dot\alpha},\mathcal A_{\alpha A},\mathcal W_{AB},\Psi_\alpha^A,\bar\Psi_{\dot\alpha A})\right|_{\theta=0}
 =\left(A_{\alpha\dot\alpha},0,\Phi^{AB},i\sqrt2\,\psi_{\alpha A},-\tfrac1{\sqrt2}\bar\psi_{\dot\alpha}^{A}\right),\qquad
 \left.\mathcal W_{12}\right|_{\theta=0}=\sqrt2\,\mathrm Z .
 \label{eq:app-super-initial}
\end{equation}
With $\mathcal N=\theta^{\alpha A}\partial_{\alpha A}$ and $\mathcal F_{\alpha\beta}=\frac{\epsilon^{\dot\gamma\dot\delta}}{-2ig}[\nabla_{\alpha\dot\delta},\nabla_{\beta\dot\gamma}]$, the on-shell recursion is
\begin{equation}
 \begin{aligned}
 \mathcal N\mathcal W_{BC}&=\theta^{\alpha A}\epsilon_{ABCD}\Psi_\alpha^D,\\
 \mathcal N\bar\Psi_{\dot\alpha B}&=\theta^{\alpha A}\nabla_{\alpha\dot\alpha}\mathcal W_{AB},\\
 \mathcal N\Psi_\beta^D&=4\theta^{\alpha D}\mathcal F_{\alpha\beta}-\tfrac{ig}{2}\theta_\beta^A[\mathcal W_{AC},\mathcal W^{DC}].
 \end{aligned}
 \label{eq:app-super-radial}
\end{equation}
We write $\left.X\right|_{[m]}$ for the part of $X$ of Grassmann weight $m$ in $\theta$.
Through degree eight we find
\begin{equation}
 \mathcal A_{\beta B}=\sum_{m=0}^7\frac{\theta_\beta^A}{m+2}\left.\mathcal W_{BA}\right|_{[m]},\qquad
 \mathcal A_{\beta\dot\alpha}=A_{\beta\dot\alpha}-\sum_{m=0}^7\frac{\theta_\beta^A}{m+1}\left.\bar\Psi_{\dot\alpha A}\right|_{[m]} .
 \label{eq:app-super-reconstruction}
\end{equation}

\section{One loop in \texorpdfstring{$R_\xi$}{Rξ} gauge}
\label{app:gauge}
\setcounter{figure}{0}
\renewcommand{\thefigure}{S\arabic{figure}}
\renewcommand{\theHfigure}{supp.\arabic{figure}}

In dimensional reduction with $d=4-2\epsilon$ and $g_d=\mu^\epsilon g$, the momentum-space $R_\xi$ propagator is
\begin{equation}
 D_{\mu\nu}^{(\xi)}(k)=-\frac{i}{k^2}\left(g_{\mu\nu}+(\xi-1)\frac{k_\mu k_\nu}{k^2}\right).
\end{equation}
The factorization $k_\mu k_\nu/(k^2)^2=(k_\mu/k^2)(k_\nu/k^2)$ gives the coordinate-space convolution with $G(k)=i/k^2$,
\begin{equation}
 \label{eq:longitudinal-convolution}
 D_{\mu\nu}^{(\xi)}(y,y')=-g_{\mu\nu}G(y'-y)+i(\xi-1)\int_z\partial_{y,\mu}G(y-z)\,\partial_{y',\nu}G(y'-z),\qquad G(x)=\frac{\Gamma(1-\epsilon)}{4\pi^{2-\epsilon}(-x^2)^{1-\epsilon}}.
\end{equation}
We use $\int_z$ to denote integration over the cover space $z\in\mathbb R^{1,3}$, with the integration measure continued to $d$ dimensions in dimensional reduction.
To compare the general $R_\xi$ gauge with the Feynman gauge $\xi=1$, we introduce the operator
\begin{equation}
 \Delta_\xi X=\frac{X(\xi)-X(1)}{\xi-1}.
\end{equation}
The longitudinal variation then satisfies
\begin{equation}
 \Delta_\xi D_{\mu\nu}(y,y')=\mu^{-2\epsilon}\partial_{y,\mu}\partial_{y',\nu}H(y'-y),\qquad H(x)=i\mu^{2\epsilon}\int_z G(x-z)G(z)=\frac{\Gamma(-\epsilon)}{16\pi^{2-\epsilon}}\bigl(-\mu^2x^2\bigr)^\epsilon.
\end{equation}
We parametrize the lifted contour by $x_t=x_i+(t-i)p_i$ for $i\leq t\leq i+1$, so that $x_{t+n}=x_t+q$.

\paragraph{Exchange between different edges.}
In $R_\xi$ gauge, the exchange between different edges contributes
\begin{equation}
 E=\sum_{i=1}^n\sum_{j=i+1}^{i'-1}I_{\rm O}(i,j),\qquad I_{\rm O}(i,j)=8\pi^2\mu^{2\epsilon}\int_i^{i+1}dt\int_j^{j+1}ds\,p_i^\mu p_j^\nu D_{\mu\nu}^{(\xi)}(x_t,x_s).
\end{equation}
For each pair of edges,
\begin{align}
 \frac{\Delta_\xi I_{\rm O}(i,j)}{8\pi^2}&=\int_i^{i+1}dt\int_j^{j+1}ds\,\partial_t\partial_s H(x_s-x_t)\notag\\
 &=H(x_{j+1}-x_{i+1})-H(x_j-x_{i+1})-H(x_{j+1}-x_i)+H(x_j-x_i).
\end{align}
The defining convolutions for $H(0)$ and $H(p_i)$ vanish in dimensional reduction because they are scaleless.
The sum over $j$ then telescopes to
\begin{align}
 \frac{\Delta_\xi E}{8\pi^2}=\sum_{i=1}^n\bigl[H(q-p_i)-H(q)\bigr].
 \label{eq:edge-exchange}
\end{align}

\paragraph{Exchange between periodic images.}
The exchange between edges $i$ and $i'$ contributes
\begin{equation}
 P=\sum_{i=1}^nI_\triangle(i,i'),\qquad I_\triangle(i,i')=8\pi^2\mu^{2\epsilon}\int_i^{i+1}dt\int_{i'}^{t+n}ds\,p_i^\mu p_i^\nu D_{\mu\nu}^{(\xi)}(x_t,x_s).
\end{equation}
Integrating the derivative with respect to $s$ at fixed $z$ gives
\begin{align}
 \frac{\Delta_\xi I_\triangle(i,i')}{8\pi^2}&=i\mu^{2\epsilon}\int_z\int_i^{i+1}dt\,\bigl[G(x_{t+n}-z)-G(x_{i'}-z)\bigr]\partial_t G(x_t-z)\notag\\
 &=i\mu^{2\epsilon}\int_z\int_i^{i+1}dt\,G(x_{t+n}-z)\partial_t G(x_t-z)+H(q)-H(q-p_i).
\end{align}
Summing over the edges,
\begin{equation}
 \label{eq:period-exchange}
 \frac{\Delta_\xi P}{8\pi^2}=\sum_{i=1}^n\bigl[H(q)-H(q-p_i)\bigr]+i\mu^{2\epsilon}\int_z\sum_{i=1}^n\int_i^{i+1}dt\,G(x_{t+n}-z)\partial_t G(x_t-z).
\end{equation}
The first term cancels $\Delta_\xi E/(8\pi^2)$, and we are left with the second term in $\Delta_\xi(E+P)/(8\pi^2)$.

\paragraph{Winding tadpole.}
The tadpole contributes
\begin{equation}
 \frac{T}{8\pi^2}=i\mu^{2\epsilon}\int_y\int_{\mathcal C}dx_t^\mu\, D_{\mu\nu}^{(\xi)}(x_t,y)J_{(\xi)}^\nu(q).
\end{equation}
Here $J_{(\xi)}^\nu(q)$ denotes the amputated tadpole, which depends only on $q$.
We use $\Delta_\xi(DJ)=(\Delta_\xi D)J_{(\xi)}+D^{(1)}\Delta_\xi J$.
The first term gives
\[
 i\int_y J_{(\xi)}^\nu(q)\int_1^{n+1}dt\,\partial_t\partial_{y,\nu}H(y-x_t)=i\int_y J_{(\xi)}^\nu(q)\,\partial_{y,\nu}\bigl[H(y-x_1-q)-H(y-x_1)\bigr]=0.
\]
It vanishes because the two terms are related by translating $y\mapsto y+q$.
Therefore, we conclude that the gauge-dependent contribution can only arise from $\Delta_\xi J$, which only receives a contribution from the gluon in the loop:
\begin{align}
 \Delta_\xi J^\nu(q)&=\left.\mathcal V^{\nu\rho\sigma}\Delta_\xi D_{\rho\sigma}(y,y')\right|_{y'=y+q},\notag\\
 \mathcal V^{\nu\rho\sigma}&=g^{\rho\sigma}(\partial_{y'}-\partial_y)^\nu
 +g^{\nu\rho}(2\partial_y+\partial_{y'})^\sigma
 -g^{\nu\sigma}(\partial_y+2\partial_{y'})^\rho.
 \label{eq:winding-vertex}
\end{align}
Using the longitudinal convolution and $D^{(1)}_{\mu\nu}=-g_{\mu\nu}G$, we have
\begin{align}
 \frac{\Delta_\xi T}{8\pi^2}
 &=i\mu^{2\epsilon}\int_{\mathcal C}dx_t^\mu\int_y D_{\mu\nu}^{(1)}(x_t,y)\left.\mathcal V^{\nu\rho\sigma}\Delta_\xi D_{\rho\sigma}(y,y')\right|_{y'=y+q}\notag\\
 &=\mu^{2\epsilon}\int_z\int_{\mathcal C}dx_t^\mu\int_y G(x_t-y)\left.\mathcal V_\mu{}^{\rho\sigma}\bigl[\partial_{y,\rho}G(y-z)\,\partial_{y',\sigma}G(y'-z)\bigr]\right|_{y'=y+q}.
\end{align}
Acting with the vertex in Eq.~\eqref{eq:winding-vertex} on the bracket, we obtain
\begin{align*}
 &\left.\mathcal V_\mu{}^{\rho\sigma}\bigl[\partial_{y,\rho}G(y-z)\,\partial_{y',\sigma}G(y'-z)\bigr]\right|_{y'=y+q}=(g_{\mu\nu}\Box_y-\partial_{y,\mu}\partial_{y,\nu})\bigl[G(y+q-z)\,\partial_y^\nu G(y-z)\bigr].
\end{align*}
Integrating by parts at fixed $z$ to transfer $(g_{\mu\nu}\Box_y-\partial_{y,\mu}\partial_{y,\nu})$ to $G(x_t-y)$ and using $\Box_y G(x_t-y)=-i\delta^{(d)}(x_t-y)$, we obtain
\begin{align}
 \frac{\Delta_\xi T}{8\pi^2}
 &=\mu^{2\epsilon}\int_z\int_{\mathcal C}dx_t^\mu\int_y \bigl[-ig_{\mu\nu}\delta^{(d)}(x_t-y)-\partial_{y,\mu}\partial_{y,\nu}G(x_t-y)\bigr]G(y+q-z)\,\partial_y^\nu G(y-z).
 \label{eq:tadpole-contact-endpoint}
\end{align}
Using $\partial_{y,\mu}G(x_t-y)=-\partial_{x_t,\mu}G(x_t-y)$ to perform the integral along the contour, we rewrite the second term as
\begin{equation*}
    \mu^{2\epsilon}\int_z\int_y\partial_{y,\nu}\bigl[G(x_1+q-y)-G(x_1-y)\bigr]\,G(y+q-z)\,\partial_y^\nu G(y-z).
\end{equation*}
The two terms are related by translation $y\mapsto y+q$ and $z\mapsto z+q$, so the result vanishes.
We are left with the contact term in Eq.~\eqref{eq:tadpole-contact-endpoint},
\begin{align}
 \frac{\Delta_\xi T}{8\pi^2}
 &=-i\mu^{2\epsilon}\int_z\int_{\mathcal C}dx_t^\nu\,G(x_t+q-z)\,\partial_{x_t,\nu}G(x_t-z).
 \label{eq:tadpole-convolution}
\end{align}
This precisely cancels the second term in Eq.~\eqref{eq:period-exchange}, which implies $\Delta_\xi(E+P+T)=0$.

\paragraph{Feynman gauge.}
In Feynman gauge $\xi=1$, we have $P(1)=0$ because it contracts two parallel null edges.
On the other hand, the amputated tadpole evaluates to
\begin{equation}
    J_{(1)}^\nu(q)=\bigl[\underbrace{d-1}_{\rm gluon}+\underbrace{10-d}_{\rm scalars}-\underbrace{1}_{\rm ghost}-\underbrace{8}_{\rm fermions}\bigr]\left.(\partial_y-\partial_{y'})^\nu G(y'-y)\right|_{y'=y+q}=0.
\end{equation}
Thus $T(1)=0$ and $E(\xi)+P(\xi)+T(\xi)=E(1)$.

\section{Comparison with Li's two-loop prescription}
\label{app:li}

\begin{figure}[!hb]
\centering
\setlength{\abovecaptionskip}{5pt}
\begin{tikzpicture}[
  boundary/.style={line width=.8pt,postaction={decorate},
    decoration={markings,mark=at position .048 with {\arrow{Stealth[length=1.85mm,width=1.35mm]}}}},
  gluon/.style={line width=.67pt},
  winding/.style={gluon,postaction={decorate},
    decoration={markings,mark=at position .72 with {\arrow{Stealth[length=1.5mm,width=1.05mm]}}}},
  cut/.style={mhvBlue,line width=.58pt,dash pattern=on 1.4pt off 1.15pt},
  seam/.style={mhvBlue,line width=.72pt},
  puncture/.style={mhvBlue,line width=.78pt,fill=white},
  group frame/.style={draw=black!38,fill=black!3,line width=.4pt,rounded corners=2pt},
  gutter rule/.style={draw=black!30,line width=.4pt},
  every node/.style={font=\footnotesize,inner sep=1.2pt,transform shape=false},
  group label/.style={font=\normalsize},
  pics/contour/.style={code={\draw[boundary] (84:.76) arc[start angle=84,end angle=-276,radius=.76];}},
  pics/four attachments/.style={code={
    \foreach \angle/\index/\attachmentanchor in {135/1/north east,45/2/north west,-45/3/south west,-135/4/south east} {
      \fill (\angle:.76) circle[radius=.9pt];
      \node[anchor=\attachmentanchor] at (\angle:.78) {$t_{\index}$};
    }
  }},
  pics/two attachments/.style={code={
    \fill (-.76,0) circle[radius=.9pt] (.76,0) circle[radius=.9pt];
    \node[left] at (-.78,0) {$x$};
    \node[right] at (.78,0) {$y$};
  }}
]
  \foreach \top/\bottom/\group in {.94/-.94/\mathcal D,-1.06/-3.09/\mathcal V,-3.21/-5.09/\mathcal B,-5.21/-9.01/\mathcal T} {
    \draw[group frame] (-1.67,\top) rectangle (12.28,\bottom);
    \draw[gutter rule] (-.36,\top) -- (-.36,\bottom);
    \node[group label] at (-1.015,{.5*(\top+\bottom)}) {$\group$};
  }

  \foreach \column/\height in {.75/0,2.73/.645,4.71/-.645} {
    \begin{scope}[shift={(\column,0)},yscale=-1]
      \pic[transform shape] {contour};
      \draw[gluon] (135:.76) -- (45:.76) (-45:.76) -- (-135:.76);
      \pic[transform shape] {four attachments};
      \draw[cut] (0,\height) -- (180:.76);
      \draw[seam] (180:.715) -- (180:.805);
      \draw[puncture] (0,\height) circle[radius=.061];
    \end{scope}
  }
  \foreach \column/\position in {7.21/-.645,9.19/0,11.17/.645} {
    \begin{scope}[xshift=\column cm,yscale=-1]
      \pic[transform shape] {contour};
      \draw[gluon] (135:.76) -- (-135:.76) (45:.76) -- (-45:.76);
      \pic[transform shape] {four attachments};
      \draw[cut] (\position,0) -- (180:.76);
      \draw[seam] (180:.715) -- (180:.805);
      \draw[puncture] (\position,0) circle[radius=.061];
    \end{scope}
  }

  \foreach \column/\position in {3.14/{(-.36,-.21)},5.96/{(-.23,.34)},8.78/{(.35,-.31)}} {
    \begin{scope}[shift={(\column,-2.14)},yscale=-1]
      \pic[transform shape] {contour};
      \draw[gluon] (150:.76) -- (0,0) -- (30:.76) (0,0) -- (-90:.76);
      \fill (0,0) circle[radius=1.05pt]
        (150:.76) circle[radius=.9pt] (30:.76) circle[radius=.9pt] (-90:.76) circle[radius=.9pt];
      \node[below left] at (150:.76) {$A$};
      \node[below right] at (30:.76) {$B$};
      \node[above] at (-90:.76) {$C$};
      \node[below] at (0,.03) {$z$};
      \draw[cut] \position -- (-150:.76);
      \draw[seam] (-150:.715) -- (-150:.805);
      \draw[puncture] \position circle[radius=.061];
    \end{scope}
  }

  \foreach \column/\height/\branch in {1.42/-.48/gluon,4.40/.48/gluon,7.38/0/winding} {
    \begin{scope}[shift={(\column,-4.15)},yscale=-1]
      \pic[transform shape] {contour};
      \draw[gluon] (-.76,0) -- (-.40,0) (.40,0) -- (.76,0);
      \draw[gluon] (-.40,0) .. controls (-.23,.33) and (.23,.33) .. (.40,0);
      \draw[\branch] (.40,0) .. controls (.23,-.33) and (-.23,-.33) .. (-.40,0);
      \fill (-.40,0) circle[radius=1.05pt] (.40,0) circle[radius=1.05pt];
      \node[below left] at (-.40,0) {$z$};
      \node[below right] at (.40,0) {$w$};
      \pic[transform shape] {two attachments};
      \draw[cut] (0,\height) -- (-90:.76);
      \draw[seam] (-90:.715) -- (-90:.805);
      \draw[puncture] (0,\height) circle[radius=.061];
    \end{scope}
  }

  \begin{scope}[shift={(10.36,-4.15)},yscale=-1]
    \pic[transform shape] {contour};
    \draw[gluon] (-.76,0) -- (.76,0);
    \draw[winding] (0,0) .. controls (.46,-.26) and (.28,-.56) .. (0,-.56)
      .. controls (-.28,-.56) and (-.46,-.26) .. (0,0);
    \fill (0,0) circle[radius=1.05pt];
    \pic[transform shape] {two attachments};
    \draw[cut] (0,-.30) -- (-90:.76);
    \draw[seam] (-90:.715) -- (-90:.805);
    \draw[puncture] (0,-.30) circle[radius=.061];
  \end{scope}

  \begin{scope}[shift={(.96,-6.16)}]
    \input{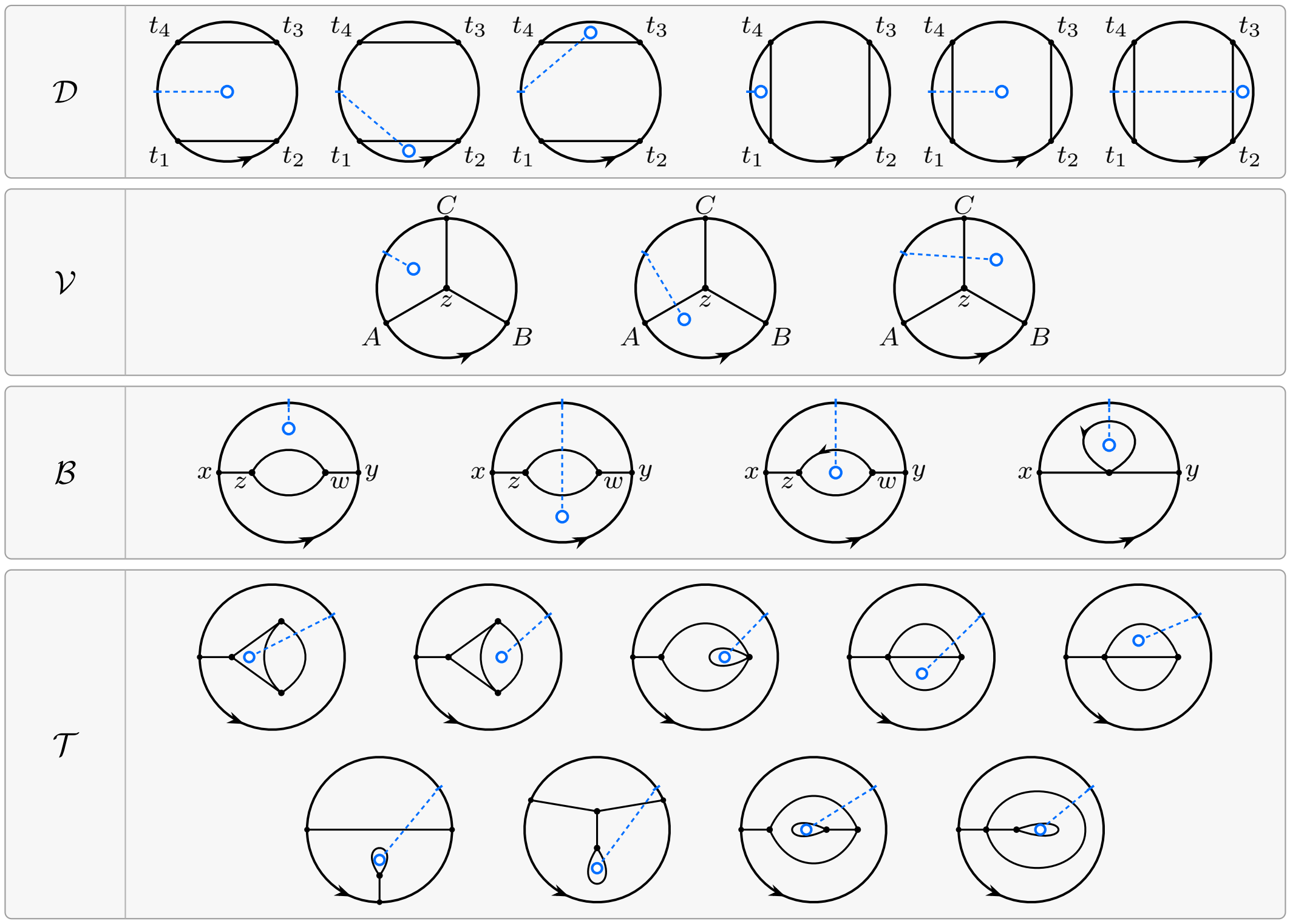}
  \end{scope}
\end{tikzpicture}
\caption{Punctured planar two-loop diagrams, with the cut joining the winding-face puncture to the contour seam.
All diagrams in the second row of $\mathcal T$ vanish in Feynman gauge by the argument at the end of Appendix~\ref{app:gauge}.}
\label{fig:disk-two-loop}
\end{figure}

In the planar limit, the response in Eq.~\eqref{eq:mhv-response} expands as
\begin{equation}
 \mathcal W=\left.\langle W[\mathcal C]\rangle_{\nu_h}\right|_{h^1}
 =1+a\mathcal W^{(1)}+a^2\mathcal W^{(2)}+\cdots,
 \qquad a=\frac{g^2N}{16\pi^2}.
\end{equation}
For simplicity, we work in Feynman gauge, where
\[
 \mathcal W^{(1)}=-E(1)-P(1)=-\sum_{i=1}^n\sum_{i<j<i'}I_{\mathrm O}(i,j),\qquad P(1)=0.
\]
At two loops, we compute punctured planar Feynman diagrams according to the prescription given in the main text:
\begin{equation}
\label{eq:disk-wilson-two-loop}
 \mathcal W^{(2)}=\mathcal D+\mathcal V+\mathcal B+\mathcal T.
\end{equation}
Omitting the scaleless diagrams, we list all remaining diagrams in Fig.~\ref{fig:disk-two-loop}.

Before BDS subtraction, Li's prescription~\cite[Eq.~(5.1)]{Li:2024twoloop} is written in terms of $(\log\mathcal W)^{(2)}=\mathcal W^{(2)}-\tfrac12(\mathcal W^{(1)})^2$.
Restoring the cusp terms $-I_{\mathrm X}(i,i+1)$, $+I_{\mathrm Y,1}(i,i+1)$ and $+I_{\mathrm Y,1}(i+1,i)$ that he omitted gives
\begin{gather}
 \begin{aligned}
 (\log\mathcal W)^{(2)}
 &=-\sum\nolimits_{i=1}^n\sum\nolimits_{i<j<k<l\leq i'}I_{\mathrm O}(i,k)I_{\mathrm O}(j,l)-\sum\nolimits_{1\leq i<j\leq n}\sum\nolimits_{j<k<i'<l<j'}I_{\mathrm O}(i,k)I_{\mathrm O}(j,l)\\
 &\quad-\sum\nolimits_{i=1}^n\sum\nolimits_{i<j<k<i'}\sum\nolimits_{m=1}^3I_{\mathrm C,m}(i,j,k)\\
 &\quad-\sum\nolimits_{i=1}^n\sum\nolimits_{i<j<i'}I_{\mathrm X}(i,j)-\sum\nolimits_{1\leq i<j\leq n}\bigl(I_{\mathrm C,2}(i,j,i')+I_{\mathrm{XC}}(j,i')\bigr)\\
 &\quad+\sum\nolimits_{i=1}^n\sum\nolimits_{i<j<k<i'}I_{\mathrm S}(i,j,k)\\
 &\quad+\sum\nolimits_{i=1}^n\sum\nolimits_{i<j<i'}\bigl(I_{\mathrm Y,1}(i,j)+I_{\mathrm Y,1}(j,i)+I_{\mathrm Y,2}(i,j)\bigr).
 \end{aligned}
 \notag
\end{gather}
We will show that $\mathcal D-\frac12(\mathcal W^{(1)})^2$ matches the $I_{\rm O},I_{\rm C},I_{\rm X},I_{\rm XC}$ terms, $\mathcal V+\mathcal B|_{g_{\mu\nu}\Box}$ matches the $I_{\rm S},I_{\rm Y}$ terms, and $\mathcal T+\mathcal B|_{\partial_\mu\partial_\nu}=0$.

\begin{figure}[!hb]
\centering
\setlength{\abovecaptionskip}{4pt}
\definecolor{liImagePurple}{HTML}{8124C7}
\begin{tikzpicture}[
  contour/.style={line width=.83pt, postaction={decorate},
    decoration={markings,mark=at position .84 with {\arrow{Stealth[length=1.55mm,width=1.13mm]}}}},
  gluon/.style={mhvBlue,line width=.72pt,line cap=round},
  over/.style={gluon,preaction={draw=black!3,line width=2.3pt}},
  group frame/.style={draw=black!38,fill=black!3,line width=.4pt,rounded corners=2pt},
  every node/.style={font=\footnotesize,inner sep=1pt},
  edge name/.style={font=\footnotesize,inner sep=1pt,text=black!75},
  integral/.style={font=\small}
]
  \newcommand{\liFrame}[3]{%
    \draw[group frame] (#1,1.35) rectangle (#2,-.81);
    \node[integral] at ({(#1+#2)/2},1.05) {$#3$};
  }
  \newcommand{\liEdge}[3]{%
    \draw[contour] (#1,0) -- (#2,0);
    \node[edge name] at ({(#1+#2)/2},-.54) {$#3$};
  }
  \newcommand{\liPoint}[2]{\fill (#1,0) circle[radius=1pt] node[below=1.8pt] {$#2$};}
  \newcommand{\liEndpoint}[2]{\fill[mhvRed] (#1,0) circle[radius=1.3pt] node[below=1.8pt] {$#2$};}
  \newcommand{\liArc}[4]{%
    \draw[#1] (#2,0) .. controls (#2,#4) and (#3,#4) .. (#3,0);
  }
  \newcommand{\liPair}[4]{%
    \liArc{gluon}{#1}{#3}{.77}
    \liArc{over}{#2}{#4}{.88}
    \liPoint{#1}{z_1}
    \liPoint{#2}{z_2}
    \liPoint{#3}{z_3}
    \liPoint{#4}{z_4}
  }
  \newcommand{\liThreeEdges}[4][3.42]{%
    \liEdge{0}{.92}{#2}
    \liEdge{1.25}{2.17}{#3}
    \liEdge{2.50}{#1}{#4}
  }
  \newcommand{\liVertex}[4]{%
    \draw[gluon] (#1,0) -- (#4,.70) -- (#2,0) (#4,.70) -- (#3,0);
    \fill[mhvBlue] (#4,.70) circle[radius=1.2pt];
  }

  \begin{scope}
    \liFrame{-.86}{4.28}{I_{\mathrm O}(i,k)I_{\mathrm O}(j,l)}
    \liEdge{0}{.65}{i}
    \liEdge{.92}{1.57}{j}
    \liEdge{1.85}{2.50}{k}
    \liEdge{2.77}{3.42}{l}
    \liPair{.27}{1.19}{2.12}{3.04}
  \end{scope}
  \begin{scope}[xshift=5.30cm]
    \liFrame{-.86}{4.28}{I_{\mathrm X}(i,j)}
    \liEdge{.25}{1.45}{i}
    \liEdge{1.97}{3.17}{j}
    \liPair{.50}{.98}{2.22}{2.70}
  \end{scope}
  \begin{scope}[xshift=10.60cm]
    \liFrame{-.86}{4.28}{I_{\mathrm{XC}}(j,i')}
    \liThreeEdges[3.63]{j}{i'}{j'}
    \liPair{.56}{1.43}{1.82}{2.81}
    \fill[liImagePurple] (3.06,0) circle[radius=1.3pt] node[above right=1.8pt and 0pt,text=liImagePurple] {$z_1+q$};
  \end{scope}

  \begin{scope}[yshift=-2.31cm]
    \liFrame{-.86}{4.28}{I_{\mathrm C,1}(i,j,k)}
    \liThreeEdges{i}{j}{k}
    \liPair{.18}{.55}{1.62}{2.87}
  \end{scope}
  \begin{scope}[xshift=5.30cm,yshift=-2.31cm]
    \liFrame{-.86}{4.28}{I_{\mathrm C,2}(i,j,k)}
    \liThreeEdges{i}{j}{k}
    \liPair{.37}{1.43}{1.82}{2.87}
  \end{scope}
  \begin{scope}[xshift=10.60cm,yshift=-2.31cm]
    \liFrame{-.86}{4.28}{I_{\mathrm C,3}(i,j,k)}
    \liThreeEdges{i}{j}{k}
    \liPair{.37}{1.62}{2.68}{3.07}
  \end{scope}

  \begin{scope}[xshift=-.64cm,yshift=-4.62cm]
    \liFrame{-.22}{3.64}{I_{\mathrm S}(i,j,k)}
    \liThreeEdges{i}{j}{k}
    \liVertex{.37}{1.62}{2.87}{1.62}
    \liPoint{.37}{z_i}
    \liPoint{1.62}{z_j}
    \liPoint{2.87}{z_k}
  \end{scope}
  \begin{scope}[xshift=3.36cm,yshift=-4.62cm]
    \liFrame{-.20}{4.82}{I_{\mathrm Y,1}(i,j)}
    \liEdge{0}{.93}{i}
    \liEdge{1.28}{1.93}{j}
    \liVertex{.33}{.93}{1.58}{.96}
    \liPoint{.33}{x}
    \liEndpoint{.93}{x_{i+1}}
    \liPoint{1.58}{y}
    \node[integral] at (2.31,.30) {$+$};
    \liEdge{2.69}{3.62}{i}
    \liEdge{3.97}{4.62}{j}
    \liVertex{2.69}{3.27}{4.27}{3.65}
    \liEndpoint{2.69}{x_i}
    \liPoint{3.27}{x}
    \liPoint{4.27}{y}
  \end{scope}
  \begin{scope}[xshift=8.57cm,yshift=-4.62cm]
    \liFrame{-.23}{6.31}{I_{\mathrm Y,2}(i,j)}
    \liEdge{0}{.67}{i}
    \liEdge{1.04}{1.71}{j}
    \liEdge{2.08}{2.75}{i'}
    \liVertex{.67}{1.36}{2.40}{1.36}
    \liEndpoint{.67}{x_{i+1}}
    \liPoint{1.36}{y}
    \liPoint{2.40}{x+q}
    \node[integral] at (3.09,.30) {$+$};
    \liEdge{3.43}{4.10}{i}
    \liEdge{4.47}{5.14}{j}
    \liEdge{5.51}{6.18}{i'}
    \liVertex{3.75}{4.79}{5.51}{4.79}
    \liPoint{3.75}{x}
    \liPoint{4.79}{y}
    \liEndpoint{5.51}{x_{i'}}
  \end{scope}
\end{tikzpicture}
\caption{Integrals needed for $(\log\mathcal W)^{(2)}$.
The Wilson edges appear in contour order, with $i'=i+n$ and $j'=j+n$.}
\label{fig:li-integrals}
\end{figure}
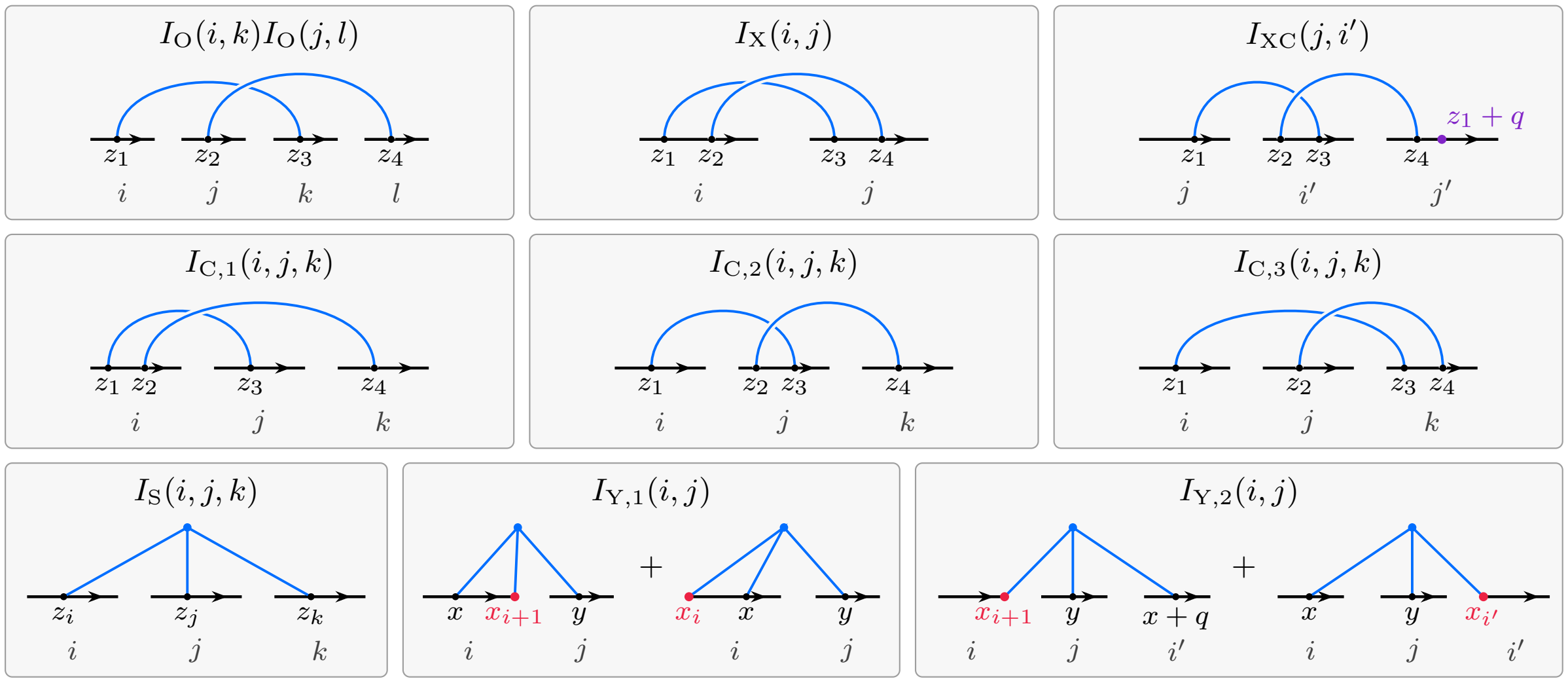

\paragraph{Matching the two-exchange terms.}

The factor $\tfrac12$ in $\tfrac12(\mathcal W^{(1)})^2$ removes the double counting under exchange of the two propagators, so we can order their starting points as $s<u$.
\begin{equation}
 \label{eq:two-exchange-square}
 \frac12(\mathcal W^{(1)})^2=\bigl(2\pi^\epsilon\mu^{2\epsilon}\Gamma(1-\epsilon)\bigr)^2\int_{\substack{1<s<u<n+1\\s<t<s+n,\ u<v<u+n}}\frac{dx_s\cdot dx_t}{\bigl(-(x_t-x_s)^2\bigr)^{1-\epsilon}}\frac{dx_u\cdot dx_v}{\bigl(-(x_v-x_u)^2\bigr)^{1-\epsilon}}.
\end{equation}
The non-crossing propagators are precisely canceled by the $\mathcal D$ diagrams in Fig.~\ref{fig:disk-two-loop}, leaving only the crossing propagators.
But it is clear from Fig.~\ref{fig:li-integrals} that the $I_{\rm O},I_{\rm C},I_{\rm X},I_{\rm XC}$ terms correspond precisely to the diagrams with crossing propagators.
For $(s\to t,u\to v)$ on the periodic edge pair $(i\to j,j\to i')$ with $1\leq i<j\leq n$, $I_{\mathrm C,2}(i,j,i')$ covers $u<t$, while $I_{\mathrm{XC}}(j,i')$ covers $t<u$ and $s+n<v$.

\paragraph{Matching the cubic vertex and metric self-energy.}
The $I_{\mathrm S}$ and $I_{\mathrm Y}$ terms in Fig.~\ref{fig:li-integrals} sum over all the diagrams in $\mathcal V$ up to the contact terms generated by integration by parts when two attachments lie on the same edge,
\begin{equation}
\label{eq:disk-vertex}
 \mathcal V-\left.(\log\mathcal W)^{(2)}\right|_{I_{\mathrm S},I_{\mathrm Y}}
 =-4\kappa\int_{1<t<s<n+1}dx_t\cdot dx_s\,
 \bigl[T(x_t,x_t,x_s)+T(x_t+q,x_t+q,x_s)+T(x_t,x_s,x_t+q)\bigr],
\end{equation}
where $T(A,B,C)=-i\int_z G(z-A)G(z-B)G(z-C)$ and $\kappa=64\pi^4\mu^{4\epsilon}$.
Summing over the gluon, ghost, scalar, fermion and quartic contributions, we obtain
\begin{equation}
\label{eq:disk-bubble}
 \begin{aligned}
 \mathcal B&=4\kappa\int_{1<t<s<n+1}dx_t^\mu\,dx_s^\nu\int_{z,w}G(x_t-z)G(w-x_s)\bigl(g_{\mu\nu}\Box_z-\partial_{z,\mu}\partial_{z,\nu}\bigr)\Pi(z-w),\\
 \Pi(z-w)&=G(z-w)^2+G(z-w+q)^2+G(z-w)G(z-w+q).
 \end{aligned}
\end{equation}
Moving $\Box_z$ in $g_{\mu\nu}\Box_z$ onto $G(x_t-z)$ sets $z=x_t$, so the three terms in $\Pi$ cancel the three contact terms in Eq.~\eqref{eq:disk-vertex} in the same order.

\paragraph{Tadpole and double gradient.}
After the one-loop tadpoles cancel (Appendix~\ref{app:gauge}), $\mathcal T$ has a single insertion, so translation invariance gives $\mathcal T[\mathcal C]=\int_{\mathcal C}dx^\mu\mathcal J_\mu(q)=q^\mu\mathcal J_\mu(q)$.
Thus $\mathcal T[\mathcal C]$ is independent of the shape of $\mathcal C$.
The double gradient in Eq.~\eqref{eq:disk-bubble} also depends only on $q$.
Using $\partial_z\Pi(z-w)=-\partial_w\Pi(z-w)$ and integrating by parts in $z$ and $w$ gives
\begin{equation}
 \begin{aligned}
 \frac{1}{4\kappa}\left.\mathcal B[\mathcal C]\right|_{\partial_\mu\partial_\nu}
 &=\int_{1<t<s<n+1}dx_t^\mu\,dx_s^\nu\int_{z,w}G(x_t-z)G(w-x_s)\partial_{z,\mu}\partial_{w,\nu}\Pi(z-w)\\
 &=\int_{1<t<s<n+1}dx_t^\mu\,dx_s^\nu\,\partial_{x_t,\mu}\partial_{x_s,\nu}Q(x_t-x_s)\\
 &=\int_{1<t<s<n+1}dt\,ds\,\partial_t\partial_s Q(x_t-x_s)
 =-q^\mu\partial_\mu Q(0)+Q(0)-Q(-q)=-q^\mu\partial_\mu Q(0),
 \end{aligned}
\end{equation}
where
\begin{equation}
 Q(x_t-x_s)=\int_{z,w}G(x_t-z)G(w-x_s)\Pi(z-w),\qquad Q(0)=Q(-q).
\end{equation}
We can therefore evaluate their sum on the straight line $x(t)=tq$, $0\leq t\leq1$.

We further add a scalar coupling $|q|n^I\phi^I$ with $n^In^I=1$ to obtain the half-BPS Wilson line
\begin{equation}
 W_{\rm BPS}=\frac1N\tr\mathcal P\exp\left[g\int_0^1dt\,\bigl(iq^\mu A_\mu(tq)+|q|n^I\phi^I(tq)\bigr)\right].
\end{equation}
A diagrammatic computation shows that $\mathcal D_{\rm BPS}=\mathcal V_{\rm BPS}=\mathcal B_{\rm BPS}|_{g_{\mu\nu}\Box}=0$, leaving
\[
 \mathcal W_{\rm BPS}^{(2)}=\mathcal T[\mathcal C]+\left.\mathcal B[\mathcal C]\right|_{\partial_\mu\partial_\nu}.
\]
On the other hand, in the supersymmetric vacuum with holonomy $\Omega$, localization gives $\langle W_{\rm BPS}\rangle_\Omega=\tr\Omega/N=h$~\cite{Ito:2011line} without quantum corrections, which implies
\[
 \mathcal T[\mathcal C]+\left.\mathcal B[\mathcal C]\right|_{\partial_\mu\partial_\nu}=\mathcal W_{\rm BPS}^{(2)}=0.
\]
This completes the comparison with Li's two-loop prescription.

\section{LHC Feynman rules for form factors and periodic Wilson loops}
\label{app:lhc}

We derive Feynman rules for the integrands of form factors and periodic Wilson loops in Lorentz harmonic chiral (LHC) superspace~\cite{Chicherin:2016lhc}, and show that they are equivalent.

The Euclidean LHC action of $\mathcal N=4$ SYM is $S_{\rm LHC}=S_{\rm CS}+S_{\rm Z}$, with
\begin{align}
 S_{\rm CS}&=2\int d^4x\,du\,d^4\theta_u^+\,\tr\!\left(
 A^{++}\partial^{+\dot\alpha}A^+_{\dot\alpha}
 -\tfrac12 A^{+\dot\alpha}\partial^{++}A^+_{\dot\alpha}
 -\frac{ig}{\sqrt2}A^{++}A^{+\dot\alpha}A^+_{\dot\alpha}\right),\\
 S_{\rm Z}&=\frac12\int d^4x\,d^8\theta\,
 \sum_{m\ge2}\frac{(ig/\sqrt2)^{m-2}}{m}
 \int\prod_{a=1}^mdu_a\,
 \frac{\tr(A^{++}_1\cdots A^{++}_m)}{(12)\cdots(m1)},
 \qquad A^{++}_a=A^{++}(x,\theta_{u_a}^+,u_a),
\end{align}
where the analytic prepotentials $A^{++}$ and $A^+_{\dot\alpha}$ depend on $(x,\theta_u^+,u)$, with $\theta_u^{+A}=u^+_\alpha\theta^{\alpha A}$ and $u^{+\alpha}u^-_\alpha=1$.
The normalized harmonic measure obeys $\int du=1$, and we write $(ab)=\langle u_a^+u_b^+\rangle$, $\partial^{++}=u^{+\alpha}\partial/\partial u^{-\alpha}$ and $\partial^+_{\dot\alpha}=u^{+\alpha}\partial_{\alpha\dot\alpha}$.
Eliminating the auxiliary fields gives $S_{\rm LHC}=S_{\rm E}-\int\tr(F\wedge F)$, where $S_{\rm E}$ is the Euclidean Wick rotation of Eq.~\eqref{eq:app-minkowski}.
The extra topological term is irrelevant for our purposes because we work with topologically trivial perturbations around the flat-connection background.
We work in the axial gauge $\xi^{-\dot\alpha}A^+_{\dot\alpha}=0$ with reference spinors satisfying $[\xi^+\xi^-]=1$ so that the cubic term of $S_{\rm CS}$ vanishes and only $S_{\rm Z}$ contains interaction vertices.
We write $x_{12}=x_1-x_2$ and $x_{12}^{\pm+}=\xi^\pm_{\dot\alpha}x_{12}^{\alpha\dot\alpha}u_{1\alpha}^+$.
The non-zero propagators are~\cite{Chicherin:2016lhc}
\begin{align}
 \langle A^{++a}(1)A^{++b}(2)\rangle_0
 &=\frac{\delta^{ab}}{\pi}\,\delta^2(x_{12}^{++})\,
   \delta^{(-2,2)}(u_1,u_2)\,\delta^{0|4}((\theta_1-\theta_2)_{u_1}^{+}),\label{eq:lhc-position-aa}\\
 \langle A^{+a}_{\dot\alpha}(1)A^{++b}(2)\rangle_0
 &=\frac{\delta^{ab}}{\pi}\,
   \frac{\xi^-_{\dot\alpha}\,\delta^2(x_{12}^{++})}{x_{12}^{-+}}\,
   \delta^{(-2,2)}(u_1,u_2)\,\delta^{0|4}((\theta_1-\theta_2)_{u_1}^{+}).
\end{align}

\tikzset{
  routing seam/.style={draw=mhvBlue!45!green!60!black,line width=.84pt},
  routing cut/.style={routing seam,dash pattern=on 1.7pt off 1.2pt}
}

\newcommand{\lhcDrawRoutingCut}[3]{%
  \coordinate (seam) at ($(#1)!.62!(#2)$);
  \draw[routing cut] (0,.29) .. controls (.24,.65) and (.91,.43) .. (.99,.68)
    .. controls (#3,.87) and (#3,1.08) .. (.80,1.37)
    .. controls (.75,1.53) and (.75,1.71) .. (seam);
  \draw[routing seam] ($(seam)-(.062,.099)$)--($(seam)+(.062,.099)$);
}

\newcommand{\lhcDrawFormEdges}{%
  \draw[ff line] (A)--(f)--(D)--(C)--(s)--(B)--(A);
  \draw[ff line] (f)--(s);
  \foreach \vertex/\leg/\side in {A/1/left,B/2/left,s/3/below,C/4/right,D/5/right}
    \draw[ff external] (\vertex)--(leg\leg) node[\side,ff label] {$\leg$};
  \foreach \vertex in {A,B,C,D,f}
    \fill[mhvBlue] (\vertex) circle[radius=1.3pt];
  \draw[mhvBlue,fill=white,line width=.8pt] (s) circle[radius=2pt];
  \node[below right=2.5pt,ff label] at (s) {$s$};
}

\tikzset{
  lhc dual/.style={
    every node/.style={font=\footnotesize,inner sep=1.5pt},
    ff line/.style={draw=mhvBlue,line width=.96pt,line cap=round},
    ff external/.style={ff line,dash pattern=on 4.2pt off 3pt},
    ff label/.style={text=mhvBlue!72!black}
  }
}

\newcommand{\lhcFormGraph}{%
  \begin{tikzpicture}[lhc dual,x=1.53cm,baseline=(current bounding box.center)]
    \coordinate (A) at (-1.32,1.42);
    \coordinate (B) at (-1.32,.28);
    \coordinate (C) at (1.32,.28);
    \coordinate (D) at (1.32,1.42);
    \coordinate (f) at (0,1.42);
    \coordinate (s) at (0,.28);
    \coordinate (leg1) at (-2.10,1.83);
    \coordinate (leg2) at (-2.10,-.13);
    \coordinate (leg3) at (0,-.44);
    \coordinate (leg4) at (2.10,-.13);
    \coordinate (leg5) at (2.10,1.83);
    \lhcDrawFormEdges
  \end{tikzpicture}%
}

\newcommand{\lhcDualOverlay}{%
  \begin{tikzpicture}[
    lhc dual,scale=2.40,
    wl contour/.style={line width=.80pt,postaction={decorate},decoration={markings,
      mark=at position .27 with {\arrow{Stealth[length=1.8mm,width=1.3mm]}}}},
    wl propagator/.style={draw=mhvRed,line width=.88pt},
    edge arrow/.style={postaction={decorate},decoration={markings,
      mark=at position ##1 with {\arrow{Stealth[length=1.7mm,width=1.25mm]}}}}
  ]
    \coordinate (x1) at (0,2.29);
    \coordinate (x2) at (-1.87,1.12);
    \coordinate (x3) at (-1.42,-.26);
    \coordinate (x4) at (1.42,-.26);
    \coordinate (x5) at (1.87,1.12);
    \coordinate (zL) at (-.73,.96);
    \coordinate (zR) at (.73,.96);
    \foreach \vertex/\next in {1/2,2/3,3/4,4/5,5/1}
      \draw[wl contour] (x\vertex)--(x\next);
    \foreach \source/\target/\position in {x4/zR/.28,zL/zR/.68,zL/x3/.72,x5/zR/.44,x1/zR/.72,x1/zL/.72,x2/zL/.44}
      \draw[wl propagator,edge arrow=\position] (\source)--(\target);
    \foreach \point in {x1,x2,x3,x4,x5,zL,zR}
      \fill (\point) circle[radius=1.18pt];
    \foreach \vertex/\side/\gap in {1/above/2pt,2/left/2pt,3/below left/1pt,4/below right/1pt,5/right/2pt}
      \node[\side=\gap] at (x\vertex) {$x_\vertex$};

    \coordinate (A) at (-.90,1.52);
    \coordinate (B) at (-1.30,.48);
    \coordinate (C) at (1.30,.48);
    \coordinate (D) at (.90,1.52);
    \coordinate (f) at (0,1.48);
    \coordinate (s) at (0,.29);
    \coordinate (leg1) at (-2.12,2.16);
    \coordinate (leg2) at (-2.12,.17);
    \coordinate (leg3) at (0,-.64);
    \coordinate (leg4) at (2.12,.17);
    \coordinate (leg5) at (2.12,2.16);
    \lhcDrawRoutingCut{x5}{x1}{.99}
    \lhcDrawFormEdges
    \foreach \source/\target/\position in {s/C/.62,f/s/.60,s/B/.62,C/D/.70,D/f/.73,f/A/.29,A/B/.68}
      \path[mhvBlue,edge arrow=\position] (\source)--(\target);
    \foreach \edge/\labelx/\labely in {1/1.28/.24,2/-.16/1.10,3/-1.28/.24,4/1.37/1.25,5/.54/1.68,6/-.57/1.68,7/-1.37/1.25}
      \node[font=\footnotesize] at (\labelx,\labely) {$e_\edge$};
  \end{tikzpicture}%
}

\subsection{Form factors}
\label{app:lhc-ff}

We can derive the form-factor Feynman rules in LHC superspace by extending the $p=2$ case~\cite{Chicherin:2016ff} to general $p$.
For simplicity, we omit the derivation and directly summarize the result, which can also be translated from twistor-space CSW Feynman rules~\cite{Adamo:2011twistor,Chicherin:2014twistor,2304.12341} using the LHC/twistor dictionary~\cite{Chicherin:2016lhc}.

\begin{figure}[!htb]
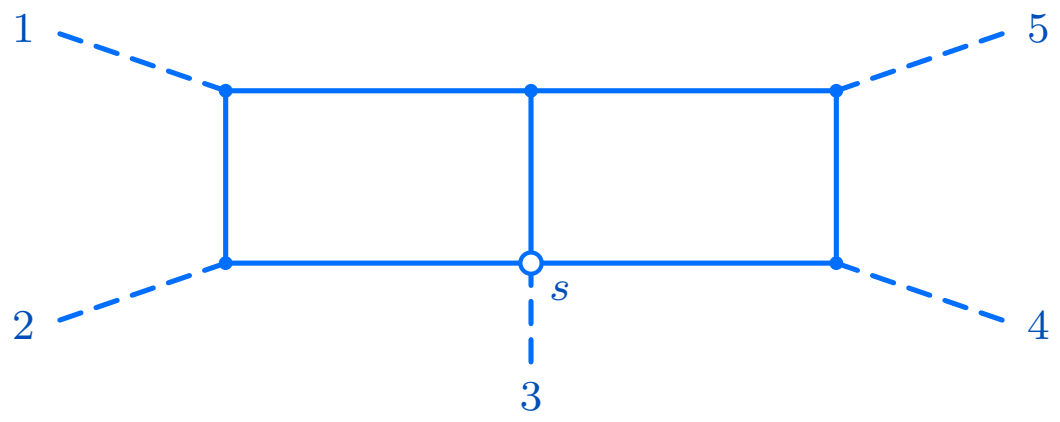

\centering
\begin{minipage}[c]{.51\linewidth}
\centering
\lhcFormGraph
\end{minipage}\hfill
\begin{minipage}[c]{.45\linewidth}
\centering
\caption{Planar form-factor graph for $(n,p,k,L)=(5,2,3,2)$.}
\label{fig:lhc-ff-example}
\end{minipage}
\end{figure}

We suppress overall normalization factors in the diagrammatic rules below.
In particular, at MHV tree level we strip off the factor $(-i\sqrt2\,g)^{-r}$ in Eq.~\eqref{eq:weak-tree}, with $r=p-2$, since $S=i\sqrt2\,g S_s$ for the same external ordering at $\gamma=0$.

To compute $\mathcal F_{p;n,k}^{(L)}$, draw connected planar Wick contractions with one source vertex $s$, $k+L$ vertices from $S_{\rm Z}$, $k+2L$ $A^{++}A^{++}$ propagators, and contract the external states with the vertices (Fig.~\ref{fig:lhc-ff-example}).
For the source vertex $s$, extending the cluster sum of~\cite{Chicherin:2016ff} to $p$ clusters gives the MHV form factor
\begin{equation}
    \mathcal V_s=\frac{\delta^4(P_s-q)\delta^{0|8}(Q_s-\gamma)}{\mathrm{PT}(s)}\frac{S_s^{p-2}}{(p-2)!},
\end{equation}
where $\mathrm{PT}(s)$ denotes the Parke-Taylor product of angle brackets in $E(s)$, the sequence of edges and external legs connected to $s$.
For our choice ${\rm Z}$ of the operator $R$-polarization, on the support $Q_s^1=Q_s^2=0$,
\begin{equation}
 S_s=-\frac12\sum_{e\prec e'\,\in E(s)}\langle\lambda_e\lambda_{e'}\rangle\big(\eta_e^1\eta_{e'}^2+\eta_{e'}^1\eta_e^2\big) .
 \label{eq:lhc-S}
\end{equation}
Each $S_{\rm Z}$ leads to an MHV vertex as usual:
\begin{equation}
    \mathcal V_f=\frac{\delta^4(P_f)\delta^{0|8}(Q_f)}{\mathrm{PT}(f)},
\end{equation}
and each internal edge with momentum $P_e$ and Grassmann variable $\eta_e$ provides $\lambda_e=P_e|\xi^-]$:
\begin{equation}
    \mathcal D_e=\frac{d^4P_e\,d^4\eta_e}{P_e^2}.
\end{equation}
The two ends of $e$ use $(P_e,\lambda_e,\eta_e)$ and $(-P_e,-\lambda_e,\eta_e)$.
To obtain the rules for the normalized form factor $F_{p;n,k}^{(L)}$, use the internal momentum integrations $d^4P_e$ to solve the momentum-conservation constraints imposed by the $\delta^4(P_f)$ factors.
Extracting the overall $\delta^{4|8}(P^{\rm ext}-q\,|\,Q^{\rm ext}-\gamma)$ and multiplying by $\mathrm{PT}(1,\ldots,n)$ from the denominator of the MHV tree, we have
\begin{equation}
 \label{eq:lhc-ff-rules}
 \mathrm{PT}(1,\ldots,n)\int\!\Bigl(\prod_e D_e\Bigr) V_s\!\prod_{f\ne s}V_f,\qquad
 \begin{aligned}
 V_f&=\frac{\delta^{0|8}(Q_f)}{\mathrm{PT}(f)},\\
 V_s&=\frac{1}{\mathrm{PT}(s)}\frac{S_s^{p-2}}{(p-2)!},\\
 D_e&=\frac{d^4\eta_e}{P_e^2},\qquad \lambda_e=P_e|\xi^-] .
 \end{aligned}
\end{equation}

\begingroup
\setlength{\abovedisplayskip}{3pt plus 2pt minus 2pt}
\setlength{\belowdisplayskip}{3pt plus 2pt minus 2pt}
\setlength{\abovedisplayshortskip}{0pt plus 2pt minus 0pt}
\setlength{\belowdisplayshortskip}{0pt plus 2pt minus 0pt}
\setlength{\textfloatsep}{6pt plus 2pt minus 2pt}
\subsection{Periodic Wilson loops}
\label{app:lhc-wl}

We will show that the periodic Wilson loop leads to LHC diagrams that are planar duals of the LHC diagrams for form factors, and provides exactly the same Feynman rules.

We mostly follow the discussion of~\cite{Chicherin:2016loop}.
Start with connected planar diagrams on a counterclockwise-oriented disk with $n$ contour edges, $L$ vertices from $S_{\rm Z}$, and $k+2L$ propagators.
In contrast to the form factor computation, here naively we would need both $A^{++}A^{++}$ and $A^{++}A^+_{\dot\alpha}$ propagators (Fig.~\ref{fig:lhc-contour}).
Each cusp $x_i$ of the Wilson loop leads to a gauge transformation from the incoming harmonic frame $\lambda_{i-1}$ to the outgoing frame $\lambda_i$,
\begin{equation}
 \begin{aligned}
 U_i[A^{++}]&=1+\sum_{m\ge1}\left(\frac{ig}{\sqrt2}\right)^m\int\left(\prod_{a=1}^mdu_a\right)\frac{\langle\lambda_i\lambda_{i-1}\rangle A^{++}_{i,1}\cdots A^{++}_{i,m}}{\langle\lambda_i u_1^+\rangle\prod_{a=1}^{m-1}(a,a{+}1)\langle u_m^+\lambda_{i-1}\rangle},
 \end{aligned}
 \label{eq:lhc-cusp-bridge}
\end{equation}
with $A^{++}_{i,a}=A^{++}(x_i,\widehat\theta_{i,u_a}^+,u_a)$, while each null edge from $x_i$ to $x_{i+1}=x_i+p_i$ leads to
\begin{equation}
 E_i=\mathcal P\exp\!\left[\frac{ig}{\sqrt2}\int_0^1dt\,\tilde\lambda_i^{\dot\alpha}A^+_{\dot\alpha}(x_i+tp_i,\widehat\theta_{i,\lambda_i}^+,\lambda_i)\right].
 \label{eq:lhc-edge-holonomy}
\end{equation}
We see that cusps and internal vertices can emit $A^{++}$ while null edges can emit $A^+_{\dot\alpha}$.
However, following the argument of~\cite{Chicherin:2016loop}, after the spurious poles cancel between edge diagrams and diagrams at adjacent cusps, the sum of all diagrams involving $A^+_{\dot\alpha}$ vanishes at generic separated points, and we can restrict to diagrams with only $A^{++}A^{++}$ propagators.

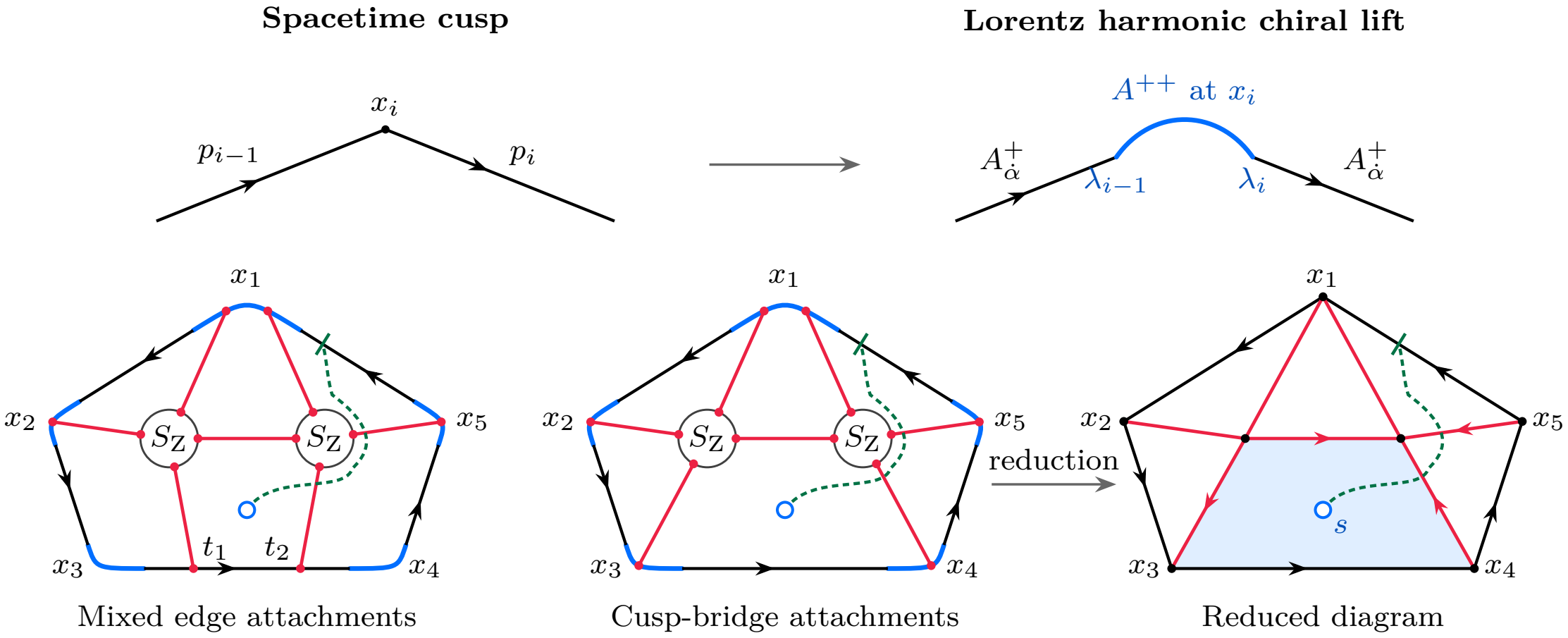
\begin{figure}[!htb]
\centering
\setlength{\abovecaptionskip}{4pt}
\begin{tikzpicture}[
  every node/.style={font=\footnotesize,inner sep=1.5pt},
  edge/.style={line width=.80pt},
  directed/.style={edge,postaction={decorate},decoration={markings,
    mark=at position .45 with {\arrow{Stealth[length=1.8mm,width=1.3mm]}}}},
  bridge/.style={draw=mhvBlue,line width=1.25pt,line cap=round},
  propagator/.style={draw=mhvRed,line width=.88pt},
  oriented propagator/.style={propagator,postaction={decorate},decoration={markings,
    mark=at position .56 with {\arrow{Stealth[length=1.7mm,width=1.25mm]}}}},
  zupnik/.style={circle,draw=black!75,fill=white,line width=.55pt,minimum size=5.4mm,inner sep=0pt,outer sep=0pt},
  hole/.style={draw=mhvBlue,fill=white,line width=.76pt},
  transition/.style={draw=black!60,line width=.65pt,-{Stealth[length=2mm,width=1.5mm]}}
]
  \node[font=\footnotesize\bfseries] at (-3.75,4.89) {Spacetime cusp};
  \node[font=\footnotesize\bfseries] at (3.75,4.89) {Lorentz harmonic chiral lift};

  \begin{scope}[shift={(-3.75,3.00)}]
    \coordinate (cusp) at (0,.86);
    \draw[directed] (-2.15,0)--(cusp) node[midway,above left=1pt] {$p_{i-1}$};
    \draw[directed] (cusp)--(2.15,0) node[midway,above right=1pt] {$p_i$};
    \fill (cusp) circle[radius=1.1pt] node[above=2pt] {$x_i$};
  \end{scope}
  \draw[transition] (-.71,3.53)--(.71,3.53);

  \begin{scope}[shift={(3.75,3.00)}]
    \coordinate (in) at (-.64,.60);
    \coordinate (out) at (.64,.60);
    \draw[directed] (-2.15,0)--(in) node[midway,above left=1pt] {$A^+_{\dot\alpha}$};
    \draw[directed] (out)--(2.15,0) node[midway,above right=1pt] {$A^+_{\dot\alpha}$};
    \draw[bridge] (in) .. controls (-.31,1.07) and (.31,1.07) .. (out)
      node[midway,above=2pt,text=mhvBlue!72!black] {$A^{++}$ at $x_i$};
    \node[below=1pt,text=mhvBlue!72!black] at (in) {$\lambda_{i-1}$};
    \node[below=1pt,text=mhvBlue!72!black] at (out) {$\lambda_i$};
  \end{scope}

  \foreach \offset/\panel in {-5.05/1,0/2,5.05/3} {
    \begin{scope}[xshift=\offset cm]
      \coordinate (v1) at (0,2.29);
      \coordinate (v2) at (-1.87,1.12);
      \coordinate (v3) at (-1.42,-.26);
      \coordinate (v4) at (1.42,-.26);
      \coordinate (v5) at (1.87,1.12);
      \ifnum\panel<3
        \coordinate (in1) at ($(v1)!.27!(v5)$);
        \coordinate (out1) at ($(v1)!.27!(v2)$);
        \draw[bridge] (in1) .. controls (v1) and (v1) .. (out1)
          coordinate[pos=.26] (bridge1right) coordinate[pos=.74] (bridge1left);
        \foreach \prev/\vertex/\next in {1/2/3,2/3/4,3/4/5,4/5/1} {
          \coordinate (in\vertex) at ($(v\vertex)!.16!(v\prev)$);
          \coordinate (out\vertex) at ($(v\vertex)!.16!(v\next)$);
          \draw[bridge] (in\vertex) .. controls (v\vertex) and (v\vertex) ..
            (out\vertex) coordinate[midway] (bridge\vertex);
        }
        \foreach \vertex/\next in {1/2,2/3,3/4,4/5,5/1}
          \draw[directed] (out\vertex)--(in\next);

        \ifnum\panel=1
          \coordinate (bottomleft) at ($(out3)!.24!(in4)$);
          \coordinate (bottomright) at ($(out3)!.76!(in4)$);
          \node[above right=1pt] at (bottomleft) {$t_1$};
          \node[above left=1pt] at (bottomright) {$t_2$};
          \node at (0,-.73) {Mixed edge attachments};
        \else
          \coordinate (bottomleft) at (bridge3);
          \coordinate (bottomright) at (bridge4);
          \node at (0,-.73) {Cusp-bridge attachments};
        \fi

        \node[zupnik] (zL) at (-.73,.96) {$S_{\rm Z}$};
        \node[zupnik] (zR) at (.73,.96) {$S_{\rm Z}$};
        \draw[propagator] (zL.east)--(zR.west);
        \fill[mhvRed] (zL.east) circle[radius=1.18pt] (zR.west) circle[radius=1.18pt];
        \foreach \bulk/\slot in {zL/bridge1left,zL/bridge2,zL/bottomleft,zR/bridge1right,zR/bridge5,zR/bottomright} {
          \coordinate (terminal) at ($(\bulk.center)!.27cm!(\slot)$);
          \draw[propagator] (terminal)--(\slot);
          \fill[mhvRed] (terminal) circle[radius=1.18pt] (\slot) circle[radius=1.18pt];
        }
      \else
        \coordinate (zL) at (-.73,.96);
        \coordinate (zR) at (.73,.96);
        \fill[mhvBlue!12] (v3)--(v4)--(zR)--(zL)--cycle;
        \foreach \vertex/\next in {1/2,2/3,3/4,4/5,5/1}
          \draw[directed] (v\vertex)--(v\next);
        \foreach \bulk/\vertex in {zL/1,zL/2,zR/1}
          \draw[propagator] (\bulk)--(v\vertex);
        \draw[oriented propagator] (v4)--(zR);
        \draw[oriented propagator] (zL)--(zR);
        \draw[oriented propagator] (zL)--(v3);
        \draw[oriented propagator] (v5)--(zR);
        \foreach \point in {v1,v2,v3,v4,v5,zL,zR}
          \fill (\point) circle[radius=1.18pt];
        \node[below right=1.5pt,text=mhvBlue!72!black] at (0,.29) {$s$};
        \node at (0,-.73) {Reduced diagram};
      \fi
      \lhcDrawRoutingCut{v5}{v1}{1.19}
      \draw[hole] (0,.29) circle[radius=.072];
      \node[above=1pt] at (v1) {$x_1$};
      \node[left=1pt] at (v2) {$x_2$};
      \node[left=1pt] at (v3) {$x_3$};
      \node[right=1pt] at (v4) {$x_4$};
      \node[right=1pt] at (v5) {$x_5$};
    \end{scope}
  }
  \draw[transition] (1.94,.53)--(3.11,.53) node[midway,above=2pt] {reduction};
\end{tikzpicture}
\caption{At top, the two null edges meeting at $x_i$ lift to $A^+_{\dot\alpha}$ holonomies joined by an $A^{++}$ bridge at fixed $x_i$.
The lower row illustrates $(n,p,k,L)=(5,2,3,2)$.
In both LHC diagrams, each Zupnik vertex $S_{\rm Z}$ supplies four $A^{++}$ fields, and the single cusp bridge at $x_1$ supplies two separate $A^{++}$ insertions.
At left, the two ordered $A^+_{\dot\alpha}$ insertions $0<t_1<t_2<1$ on the null edge $x_3\to x_4$ give mixed attachments that vanish in the sum at generic separated points.
The middle panel shows a separate LHC contraction with attachments at the $x_3$ and $x_4$ bridges, which reduces to the diagram at right with the punctured face $s$ shaded.
The dashed cut runs from $s$ to the seam on $p_5$.
In the reduced diagram, the two crossed propagators point from $x_4$ and $x_5$ to the right bulk vertex and carry image number $+1$, with all other propagators carrying image number $0$.}
\label{fig:lhc-contour}
\end{figure}

Up to now, we have focused on local properties of the LHC superspace method, which applies both to ordinary spacetime $\mathbb R^{1,3}$ and the compactified spacetime $M_q$.
We now look at the effect of the holonomy and scalar VEVs by studying the LHC formalism on $M_q$.
As in the spacetime computation discussed in the main text, each adjoint propagator on the quotient space lifts to a sum over images, with opposite powers of the holonomy $\Omega$ on its two color lines.
On the other hand, since $A^{++}=\theta^{+A}\theta^{+B}\left.\mathcal W_{AB}\right|_{\theta=0}/\sqrt2+\cdots$, the scalar VEV shifts $A^{++}\mapsto A^{++}+A^{++}_{\rm bg}$, where
\begin{equation}
    A^{++}_{\rm bg}(\Theta_v^+,v)=2\mathrm Z_\infty\langle v^+\Theta^1\rangle\langle v^+\Theta^2\rangle.
\end{equation}
Effectively, this means we now have two types of insertions at the cusp factors $U[A^{++}]$ and the internal vertices $S_{\rm Z}$, either $A^{++}$ or $A^{++}_{\rm bg}$.
Thus, generically, a face $f$ can have $w_f$ color windings and $\ell_f$ background insertions, which leads to a factor of $\rho_{w_f,\ell_f}=N^{-1}\tr(\Omega^{w_f}\mathrm Z_\infty^{\ell_f})$.
For the joint distribution~\eqref{eq:weak-spectrum},
\begin{equation}
    \rho_{w_f,\ell_f}=z^{\ell_f}\int d\nu_{h,r}e^{iw_f\phi+i\ell_f\psi}=z^{\ell_f}(\delta_{w_f,0}\delta_{\ell_f,0}+h\delta_{w_f,+1}\delta_{\ell_f,+r}+h\delta_{w_f,-1}\delta_{\ell_f,-r}),
\end{equation}
so selecting the $hz^r$ component leads to a single punctured face $s$ with $w_s=1$ and $\ell_s=r$ since $\sum_f w_f=1$.
Diagrammatically, we puncture the face $s$ and draw a cut from the puncture to the seam on the Wilson loop contour, and assign momentum $P_e=y_B-y_A+m_eq$ to each propagator $e:y_A\to y_B$.
Here $m_e$ is the signed intersection number, with $+1$ when the cut, oriented from the puncture to the seam, crosses from the left of $e$ to its right and $-1$ for the reverse.
The seam must be chosen uniformly across all diagrams.
Once we have fixed the seam and a particular punctured diagram, different ways of drawing the cut lead to equivalent integrands (Fig.~\ref{fig:lhc-punctures}).

\begin{figure}[!htb]
\centering
\setlength{\abovecaptionskip}{4pt}
\begin{tikzpicture}[
  scale=1.30,
  every node/.style={font=\footnotesize,inner sep=1.5pt},
  contour/.style={line width=.80pt,postaction={decorate},decoration={markings,
    mark=at position .45 with {\arrow{Stealth[length=1.8mm,width=1.3mm]}}}},
  propagator/.style={draw=mhvRed,line width=.88pt,postaction={decorate},decoration={markings,
    mark=at position #1 with {\arrow{Stealth[length=1.7mm,width=1.25mm]}}}},
  edge label/.style={text=mhvRed!80!black},
  hole/.style={draw=mhvBlue,fill=white,line width=.76pt}
]
  \foreach \offset/\panel in {-3.0/1,3.0/2} {
    \begin{scope}[xshift=\offset cm]
      \coordinate (x1) at (0,2.29);
      \coordinate (x2) at (-1.87,1.12);
      \coordinate (x3) at (-1.42,-.26);
      \coordinate (x4) at (1.42,-.26);
      \coordinate (x5) at (1.87,1.12);
      \coordinate (yL) at (-.73,.96);
      \coordinate (yR) at (.73,.96);
      \coordinate (s) at (0,.29);
      \fill[mhvBlue!12] (x3)--(x4)--(yR)--(yL)--cycle;
      \foreach \vertex/\next/\side in {1/2/above left,2/3/left,3/4/below,4/5/right,5/1/above right}
        \draw[contour] (x\vertex)--(x\next) node[midway,\side=2pt] {$p_\vertex$};
      \draw[propagator=.56] (x4)--(yR) node[pos=.58,below left=1pt,edge label] {$e_1$};
      \draw[propagator=.40] (yL)--(yR) node[pos=.35,above=3pt,edge label] {$e_2$};
      \draw[propagator=.56] (yL)--(x3) node[midway,right=4pt,edge label] {$e_3$};
      \draw[propagator=.56] (x5)--(yR) node[pos=.43,above=1pt,edge label] {$e_4$};
      \draw[propagator=.67] (x1)--(yR);
      \draw[propagator=.56] (x1)--(yL) node[midway,left=2pt,edge label] {$e_6$};
      \draw[propagator=.56] (x2)--(yL) node[midway,above=1pt,edge label] {$e_7$};
      \foreach \vertex/\side in {1/above,2/left,3/below left,4/below right,5/right}
        \fill (x\vertex) circle[radius=1.18pt] node[\side=1pt] {$x_\vertex$};
      \fill (yL) circle[radius=1.18pt] node[below right=1pt] {$y_L$}
            (yR) circle[radius=1.18pt] node[below left=1pt] {$\ifnum\panel=1\relax y_R\else y_R'\fi$};
      \ifnum\panel=1
        \lhcDrawRoutingCut{x5}{x1}{1.19}
        \node[edge label] at (.18,1.46) {$e_5$};
      \else
        \coordinate (seam) at ($(x5)!.62!(x1)$);
        \draw[routing cut] (s) .. controls (.05,.62) and (.08,.83) .. (.15,1.13)
          .. controls (.20,1.45) and (.20,1.89) .. (.41,1.92)
          .. controls (.48,1.94) and (.61,1.77) .. (seam);
        \draw[routing seam] ($(seam)-(.062,.099)$)--($(seam)+(.062,.099)$);
        \node[edge label] at (.66,1.53) {$e_5$};
      \fi
      \draw[hole] (s) circle[radius=.072];
      \node[below right=1.5pt,text=mhvBlue!72!black] at (s) {$s$};
    \end{scope}
  }
\end{tikzpicture}
\caption{Two routings of a punctured diagram related by the change of integration variable $y_R'=y_R+q$ from left to right.
Their integrands satisfy $F'(y_R')=F(y_R'-q)$ and agree in terms of the momenta $\{P_e\}$, with $P_{e_5}'=y_R'-x_1-q=y_R-x_1=P_{e_5}$.
}
\label{fig:lhc-punctures}
\end{figure}
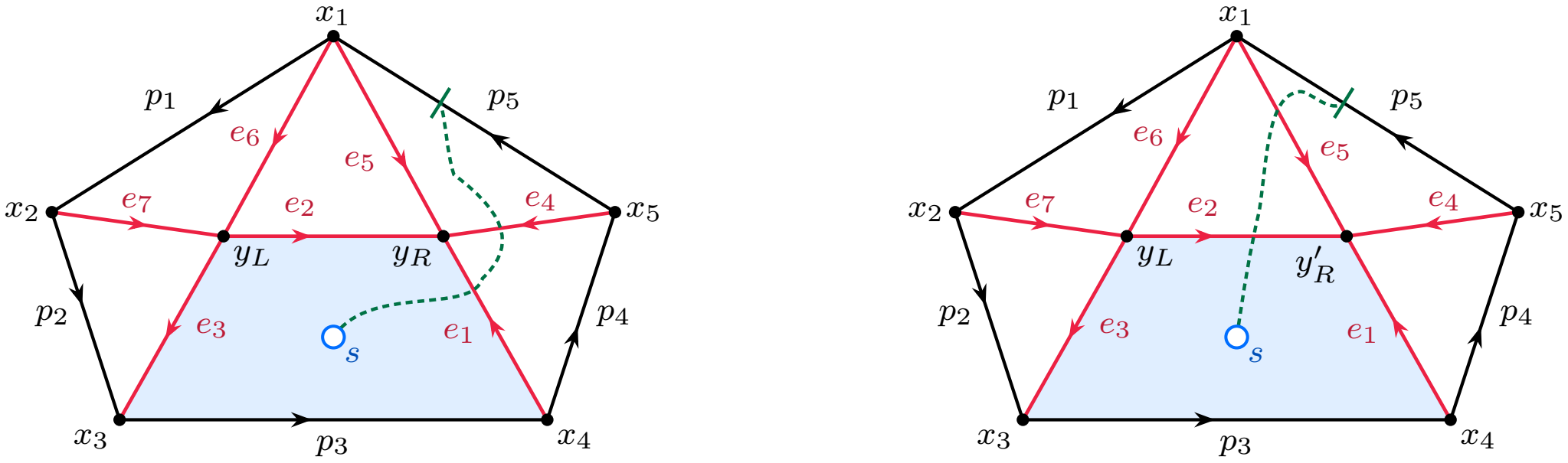

\clubpenalty=10000
For each propagator $e:A\to B$ within a diagram, denoting the rest of the diagram by $\mathcal K(u_A^+,u_B^+)$, we have from Eq.~\eqref{eq:lhc-position-aa}
\begin{align*}
 &\int du_B\,du_A\,\mathcal K(u_A^+,u_B^+)\langle A^{++a}(B)A^{++b}(A)\rangle\\
 &\quad=\frac{\delta^{ab}}{\pi}\int du_B\,\mathcal K(u_B^+,u_B^+)\,\delta^2(\langle u_B^+|P_e|\xi^+])\,\delta^{0|4}((\Delta\theta_e)_{u_B}^{+})\\
 &\quad=\frac{\delta^{ab}}{\pi^2}\,\mathcal K(\lambda_e,\lambda_e)\,\frac{\delta^{0|4}(\langle\lambda_e\,\Delta\theta_e\rangle)}{P_e^2}\\
 &\quad=\frac{\delta^{ab}}{\pi^2}\,\mathcal K(\lambda_e,\lambda_e)\int\frac{d^4\eta_e}{P_e^2}\,\delta^{0|8}(\Delta\theta_e-\lambda_e\eta_e),
\end{align*}
where $\lambda_e=P_e|\xi^+]$ and $\Delta\theta_e=\theta_B-\theta_A$, with $\theta=\widehat\theta_i$ at a cusp $x_i$.
Effectively, each edge leads to a factor
\begin{equation}
    D_e=d^4\eta_e/P_e^2,
    \label{eq:lhc-wl-De}
\end{equation}
and imposes the constraints that $u_A^+$ and $u_B^+$ have the same projective direction as $\lambda_e$ and that $\Delta\theta_e=\lambda_e\eta_e$.

We are now ready to establish the effective Feynman rules for the periodic Wilson loop in LHC superspace.
Let us first consider $r=0$, without $A^{++}_{\rm bg}$ insertions.
Each corner is bounded by two consecutive edges with some $\lambda_e$ at a cusp or an internal vertex, with the edges being null Wilson lines ($\lambda_e=\lambda_i$) or $A^{++}A^{++}$ propagators ($\lambda_e=P_e|\xi^+]$).
The denominators of $S_{\rm Z}$ and the cusp bridges $U[A^{++}]$ contribute $1/\mathrm{PT}(f)$ for each face $f$, with $\mathrm{PT}(f)$ denoting the Parke-Taylor product of all the $\lambda_e$ along its oriented boundary $E(f)$.
In face order, a reversed propagator uses $\lambda_{-e}=-\lambda_e$ and $\eta_{-e}=\eta_e$, and the $i$-th null Wilson line uses $\eta_e=\widehat\eta_i$.
The numerator of $S_{\rm Z}$ is trivial, while the numerators of all cusp bridges in face order contribute $\mathrm{PT}(1,\ldots,n)$.
So the Parke-Taylor factors of a punctured diagram lead to
\begin{equation}
    \mathrm{PT}(1,\ldots,n)\prod_f\frac1{\mathrm{PT}(f)}.
    \label{eq:lhc-wl-PT}
\end{equation}
On the other hand,
\[
 \int\prod_{A=1}^L d^8\theta_A\prod_e\delta^{0|8}(\Delta\theta_e-\lambda_e\eta_e)
 =\prod_{f\ne s}\delta^{0|8}(Q_f),\quad\text{where }Q_f=\sum_{e\in E(f)}\lambda_e\eta_e.
\]
Hence, each unpunctured face contributes
\begin{equation}
    V_f=\frac{\delta^{0|8}(Q_f)}{\mathrm{PT}(f)},
    \label{eq:lhc-wl-Vf}
\end{equation}
while the punctured face contributes
\begin{equation}
    V_s=\frac1{\mathrm{PT}(s)},\quad\text{for }p=2.
\end{equation}

Now, consider $r>0$.
As discussed above, the unpunctured faces are unchanged, but the punctured face receives an additional $r$ insertions of $A^{++}_{\rm bg}$, and we must sum over all possible ways of inserting them at the corners of the punctured face.
We will see that the net effect is to dress $V_s$ with an extra factor of $S_s^r/r!$.

With $E(s)=(b_1,\ldots,b_{d_s})$ and $b_{d_s+1}=b_1$, consider a single insertion between edges $b_j$ and $b_{j+1}$.
At the $j$-th corner where the two edges meet, with odd coordinate $\Theta_j$, the scalar insertion replaces
\[
 \frac{1}{\langle b_jb_{j+1}\rangle}
 \ \longrightarrow\
 \frac{-(ig/\sqrt2)\,dv\,A^{++}_{\rm bg}(v)}{\langle b_jv\rangle\langle vb_{j+1}\rangle}
 =\frac{i\sqrt2\,g\,\mathrm Z_\infty\,dv}{\langle b_jb_{j+1}\rangle}\,G_j(v),
\]
where $G_j(v)=-\frac{\langle b_jb_{j+1}\rangle}{\langle b_jv\rangle\langle vb_{j+1}\rangle}\langle v\Theta_j^1\rangle\langle v\Theta_j^2\rangle$, with $v$ standing for $v^+$ and $b_j$ for $\lambda_{b_j}$ in spinor brackets.
If the $j$-th corner has multiple insertions, we can compute the contribution as follows.
After the first $m-1$ insertions, the corner is populated with $(a_0,\ldots,a_m)=(b_j,v_1,\ldots,v_{m-1},b_{j+1})$, and summing over the positions of the $m$-th insertion leads to a telescopic sum
\begin{equation}
    -\langle v_m\Theta_j^1\rangle\langle v_m\Theta_j^2\rangle\sum_{\ell=0}^{m-1}\frac{\langle a_\ell a_{\ell+1}\rangle}{\langle a_\ell v_m\rangle\langle v_ma_{\ell+1}\rangle}=-\langle v_m\Theta_j^1\rangle\langle v_m\Theta_j^2\rangle\frac{\langle b_jb_{j+1}\rangle}{\langle b_jv_m\rangle\langle v_mb_{j+1}\rangle}=G_j(v_m),
\end{equation}
where we have used the Schouten identity
\begin{equation}
    \frac{\langle ab\rangle}{\langle av\rangle\langle vb\rangle}=\frac{\langle aw\rangle}{\langle av\rangle\langle vw\rangle}-\frac{\langle bw\rangle}{\langle bv\rangle\langle vw\rangle}.
\end{equation}
Dividing by $m!$ to account for the arbitrary ordering of the insertions, we obtain the following dressing factor for a corner with $m$ insertions
\begin{equation}
    \frac{(i\sqrt2g{\rm Z}_\infty)^m}{m!}\prod_{\ell=1}^mdv_\ell G_j(v_\ell).
\end{equation}
Summing over the ways of distributing the $r$ insertions across $d_s$ corners, we obtain the total dressing factor
\begin{equation}
    \frac{(i\sqrt2g{\rm Z}_\infty)^r}{r!}\prod_{\ell=1}^rdv_\ell\left(\sum_{j=1}^{d_s}G_j(v_\ell)\right).
\end{equation}

Define $T_j^A=\langle v\Theta_j^A\rangle$, which satisfies $T_j^A-T_{j-1}^A=\langle vb_j\rangle\eta_{b_j}^A$.
Using the Schouten identity again with an auxiliary spinor $w$, we have
\begin{equation}
    \sum_{j=1}^{d_s}G_j(v)=-\sum_{j=1}^{d_s}T_j^1T_j^2\left(\frac{\langle b_jw\rangle}{\langle b_jv\rangle\langle vw\rangle}-\frac{\langle b_{j+1}w\rangle}{\langle b_{j+1}v\rangle\langle vw\rangle}\right)=-\sum_{j=1}^{d_s}(T_j^1T_j^2-T_{j-1}^1T_{j-1}^2)\frac{\langle b_jw\rangle}{\langle b_jv\rangle\langle vw\rangle}.
\end{equation}
Since $\sum_f Q_f=\sum_i\lambda_i\widehat\eta_i=0$, the unpunctured face constraints imply $Q_s=0$ and we obtain $S_s$ from Eq.~\eqref{eq:lhc-S},
\begin{equation}
    \sum_{j=1}^{d_s}G_j(v)=-\frac12\sum_{j=1}^{d_s}\sum_{1\leq l<j}\langle b_lb_j\rangle(\eta_{b_l}^1\eta_{b_j}^2+\eta_{b_j}^1\eta_{b_l}^2)=S_s.
\end{equation}
Since this is constant in $v$, all harmonic integrals give $\int dv_\ell=1$, and after extracting $(i\sqrt2g\mathrm Z_\infty)^r$ we see that the punctured face dresses the $p=2$ case with $S_s^r/r!$,
\begin{equation}
    V_s=\frac1{\mathrm{PT}(s)}\frac{S_s^r}{r!}.
    \label{eq:lhc-wl-Vs}
\end{equation}

Comparing Eqs.~\eqref{eq:lhc-wl-De}, \eqref{eq:lhc-wl-PT}, \eqref{eq:lhc-wl-Vf}, and \eqref{eq:lhc-wl-Vs} with Eq.~\eqref{eq:lhc-ff-rules}, we see that the Wilson loop computation matches the form factor computation at $(\widehat\eta,\gamma=0)$ exactly diagram by diagram through planar duality (Fig.~\ref{fig:lhc-dual}), if we choose the axial gauge reference $\xi^+_{\rm WL}=\xi^-_{\rm FF}$ in the two computations.

\begin{figure}[!htb]
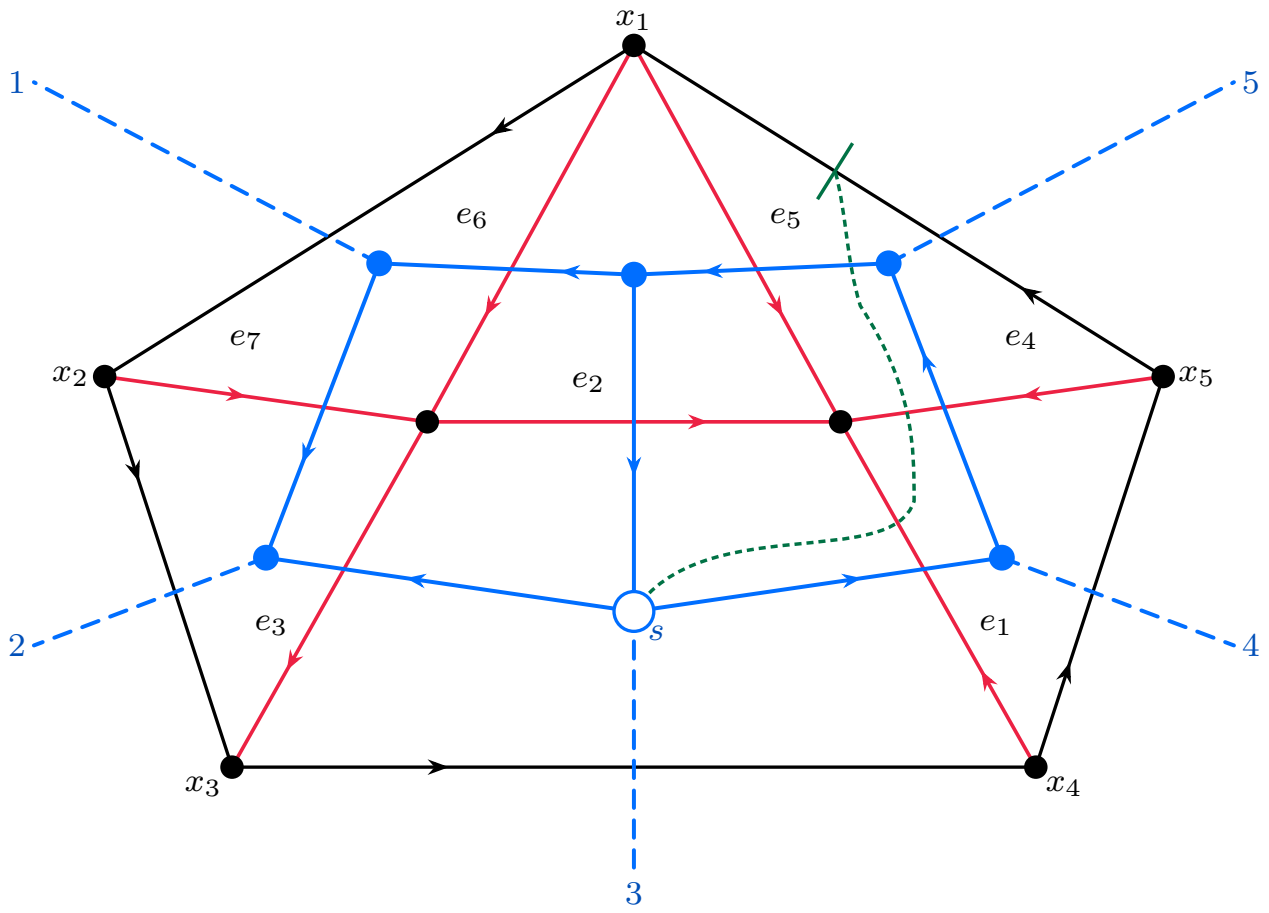

\centering
\scalebox{0.78}{\lhcDualOverlay}
\caption{Planar duality between LHC diagrams used in the form factor computation and the Wilson loop computation.}
\label{fig:lhc-dual}
\end{figure}

\endgroup

\end{document}